\documentclass[11pt,journal,onecolumn]{IEEEtran}

\usepackage[T1]{fontenc}
\let\OriginalAtopWithDelims\atopwithdelims
\usepackage{amsmath,amssymb,amsfonts,amsthm,mathtools}
\usepackage{mathrsfs,enumitem}
\usepackage{graphicx,xcolor,microtype}
\usepackage{cite,etoolbox}
\usepackage[hidelinks,bookmarksnumbered]{hyperref}
\hypersetup{pdftitle={On the Maximum Capacity of Coloring-Channel Sequences},
            pdfsubject={Zero-error capacity and optimal channel design}}
\renewcommand{\choose}{\OriginalAtopWithDelims()}
\allowdisplaybreaks[2]
\newtheorem{theorem}{Theorem}
\newtheorem{lemma}{Lemma}
\newtheorem{corollary}{Corollary}

\DeclarePairedDelimiter\abs{\lvert}{\rvert}

\DeclarePairedDelimiter\parenv{\lparen}{\rparen}

\DeclarePairedDelimiter\set{\{}{\}}

\newtheorem{problem}[theorem]{Problem}
\renewcommand{\le}{\leqslant}
\renewcommand{\leq}{\leqslant}
\renewcommand{\ge}{\geqslant}
\renewcommand{\geq}{\geqslant}

\newcommand{\cF}{\mathcal{F}}

\newcommand{\cH}{\mathcal{H}}

\newcommand{\N}{\mathbb{N}}

\newcommand{\Z}{\mathbb{Z}}

\newcommand{\eqdef}{\triangleq}

\newcommand{\bu}{\boldsymbol{u}}
\newcommand{\bv}{\boldsymbol{v}}

\newcommand{\bx}{\boldsymbol{x}}
\newcommand{\by}{\boldsymbol{y}}

\newcommand{\balpha}{\boldsymbol{\alpha}}
\newcommand{\bbeta}{\boldsymbol{\beta}}

\DeclareMathOperator{\sun}{\mathsf{sf}}

\DeclareMathOperator{\ccap}{\mathsf{cap}}

\title{On the Maximum Capacity of Coloring Channel Sequences}

\author{
Wenjun Yu,~\IEEEmembership{Member,~IEEE}, Gennian Ge, and Moshe~Schwartz,~\IEEEmembership{Fellow,~IEEE}%
\thanks{Wenjun Yu is with the State Key Laboratory of Integrated Services Networks, Xidian University, Xi'an 710071, China, and with the Institute of Mathematics and Interdisciplinary Sciences, Xidian University, Xi'an 710126, China (e-mail: yuwenjun@xidian.edu.cn).}
\thanks{Gennian Ge is with the School of Mathematical Sciences, Capital Normal University, Beijing 100048, China (e-mail: gnge@zju.edu.cn).
}%
\thanks{Moshe Schwartz is with the Department of Electrical and Computer Engineering, McMaster University, Hamilton, ON, L8S 4K1, Canada
   (e-mail: schwartz.moshe@mcmaster.ca).}%
}
\date{}

\begin{document}
\maketitle

\begin{abstract}
A sequence of letters is transmitted in parallel over several
coloring channels. Each channel passes the letters in a prescribed
subset of the alphabet and deletes the others. We study a fundamental
problem concerning the capacity of coloring channels. Given $t$
coloring channels, each defined by a subset of size $k$ of a fixed
alphabet, what is the maximum possible capacity, and which families
of coloring channels attain it?
We first establish a connection between the capacity of a family
of coloring channels and the independence polynomial of its pairs
graph via trace monoids. Using this connection, we determine the
exact capacities of several families of coloring channels, including
cycles of arbitrary length and sunflowers with petals of arbitrary
sizes. We show that, for $t$ channels of prescribed sizes
$2\le k_i\le K$, a sunflower with a core of size one is the
unique optimal family up to a permutation of the alphabet whenever
$t\ge\max\{2^{14},2^{K-1}\}$ and the alphabet contains at least
$1+\sum_{i=1}^t(k_i-1)$ letters. In particular, for each fixed
channel size, this proves the sunflower conjecture  of Bariffi et al.~
\cite[Conjecture~VII.14]{BCWY26} for all
sufficiently large numbers of channels. For three channels of
equal size, we determine the maximum capacity over every admissible
alphabet by comparing at most seven explicitly specified
polynomials. We also identify parameter ranges in which incomplete
pairwise balanced designs attain the upper bound obtained from
the graph of covered pairs.
\end{abstract}


\section{Introduction}\label{sec:intro}

The coloring channel was introduced by Bariffi, Wachter-Zeh, and
Yaakobi~\cite{BarWacYaa25} in connection with the problem of protein
identification. In the approach studied by Ohayon et al.~\cite{OhaEtAl19},
only certain types of amino acids are fluorescently labeled.
Identifying the amino acids with the letters of an alphabet, we
obtain a channel specified by the subset of letters that are labeled.
When a sequence is transmitted over this channel, the receiver
observes these letters in the order in which they were transmitted. Consider, for example, the sequence $25314$, transmitted in parallel
over the two coloring channels $\{1,2,3\}$ and $\{3,4,5\}$. The
received sequences are $231$ and $534$, respectively. Although
every letter is observed by at least one of the channels, neither
channel observes both $2$ and $5$. Thus, $25314$ and $52314$ give
rise to the same two outputs, and the receiver cannot tell which
of the two sequences was transmitted.

The problem of recovering a sequence from several of its subsequences
was studied by Levenshtein~\cite{Lev01,LevSub01} in the context of
sequence reconstruction. Horovitz and Yaakobi~\cite{HorYaa19}
subsequently studied reconstruction over non-identical channels.
In a coloring channel, whether a letter is deleted depends solely on whether it belongs to the subset of the alphabet prescribed by the channel. In particular, either all occurrences of a letter
are deleted or all of them are observed. Given a sequence of coloring channels, we may restrict the transmitted
sequences to the codewords of a \emph{reconstruction code}, in which
distinct codewords give rise to distinct tuples of received sequences.
The receiver can then uniquely recover the transmitted codeword.
The highest asymptotic rate of such codes is the \emph{capacity}
of the sequence of coloring channels.

Bariffi, Wachter-Zeh, and Yaakobi~\cite[Thm.~4]{BarWacYaa25} showed
that every input sequence can be reconstructed if and only if every
pair of distinct letters is contained in at least one channel.
For channels of equal size, this is precisely the condition that
the corresponding subsets form a covering design for
pairs~\cite{GorSti07}. Yu and Schwartz~\cite{YuSch26} determined
the exact capacities of several sequences of coloring channels,
including sunflowers with equal-sized petals, two intersecting sets,
and paths. They also obtained lower and upper bounds on the capacity
of a cycle.

A useful observation of Yu and Schwartz~\cite[Thm.~9]{YuSch26} is
that the capacity depends only on the \emph{pairs graph} $G$. Its
vertices are the letters of the alphabet, and two distinct letters
are adjacent if some channel contains both. In our example, $2$ and
$5$ are nonadjacent in $G$. More generally, interchanging two
consecutive letters that are nonadjacent in $G$ leaves all the
channel outputs unchanged. Such interchanges are the defining relations of a \emph{trace
monoid}~\cite{Maz95}. Suppose first that every letter of the
alphabet occurs in some channel. Two sequences yield the same
outputs if and only if one can be obtained from the other by a
succession of these interchanges~\cite[Prop.~1.1]{CorPer85}.
Thus, counting distinct outputs amounts to counting traces.
By the Cartier--Foata inversion formula~\cite{CF69}, the generating
function for the number of traces of each length is $1/\mu_G(z)$,
where $\mu_G(z)$ is the signed independence polynomial of $G$.
It follows from the growth rate of the number of
traces~\cite{GolSan00,AbbMai15} that the capacity is $\log_q \frac{1}{r_G}$,
where $q$ is the alphabet size and $r_G$ is the smallest positive
root of $\mu_G(z)$.

We use this formula to determine the exact capacity of a cycle
of arbitrary length, answering the question posed
in~\cite{YuSch26}. We also determine the capacity of a
sunflower whose petals need not have the same size. For a general
family, however, the formula need not yield a closed-form expression.
Even obtaining the coefficients of the polynomial can be difficult.

For now, the channels have been given. We now ask the main question
of this paper. Given the alphabet, the number of channels, and
their sizes, which letters should each channel observe so as to
maximize the capacity? For simplicity, assume first that each of the $t$ channels contains
$k$ letters from the alphabet $[q]=\{1,\ldots,q\}$. We denote by
$\binom{[q]}{k}$ the collection of all $k$-subsets of $[q]$. Then we can identify the $t$ distinct channels with a family
$\cF\subseteq\binom{[q]}{k}$ and denote its capacity by $\ccap(\cF)$.

Bariffi, Cohen, Wachter-Zeh, and Yaakobi~\cite{BCWY26}
studied the maximum growth rate of $t$ coloring channels of
size $k$ without restricting the size of their union. They
also asked how the answer changes when at most $q$ letters
are available~\cite[following Problem~II.13]{BCWY26}.
In our notation, the growth rate of a family $\cF$ is
$q^{\ccap(\cF)}$. This quantity is unchanged when unused
letters are added to the alphabet.

We study the extremal problem for a prescribed alphabet $[q]$.
The restriction on the alphabet can change both the maximum
growth rate and the structure of the optimal families.

\begin{problem}\label{prob:max}
Given $q$, $k$, and $t$, determine the maximum capacity
\[
 c(q,k,t)\eqdef
 \max\left\{\ccap(\cF)\,\middle|\,
       \cF\subseteq\binom{[q]}{k},\ \abs{\cF}=t\right\}
\]
and characterize all families $\cF$ attaining this maximum.
\end{problem}

Recently, Bariffi et al.~\cite[Problem~II.13]{BCWY26} studied the maximum
growth rate over an unrestricted alphabet. In Problem~\ref{prob:max},
we fix the alphabet size $q$, which may change both the maximum
growth rate and the structure of the optimal families. For three channels of a common size $k$, we reduce the exact
optimization for every $q>k$ to at most seven candidates.
The restriction on $q$ can exclude every unrestricted optimizer.
For other parameter ranges, we show when a decomposition of the
optimal pairs graph yields an optimal family of channels. Our main result, Theorem~\ref{thm:eventual-sunflower}, shows
that for $t\ge\max\{2^{14},2^{k-1}\}$ and $q\ge1+(k-1)t$,
the unique optimal family, up to a permutation of the alphabet,
is a sunflower with a core of size one. The condition on $q$
is precisely the condition for this family to exist. Taking
$q=tk$ proves the conjecture of Bariffi et al.
\cite[Conjecture~VII.14]{BCWY26} throughout this range of $t$
and $k$. The theorem also allows the channel sizes to differ.

If $q<1+(k-1)t$, the alphabet is too small to accommodate such
a sunflower. For certain smaller alphabets, an optimal family
can be obtained from a block design. Let $k\ge3$ and let
$A\subseteq[q]$ have size $1\le a<q$. Suppose that no two letters
in $A$ occur together in any channel, whereas every other pair
occurs together in exactly one channel. Such a family is an
\emph{incomplete pairwise balanced design} (IPBD) with block size
$k$ and hole $A$. Equivalently, its blocks form a
$K_k$-decomposition of $K_q\setminus K_a$~\cite{DukLamLin16,DukLam19}. Rees and Stinson~\cite{ReeSti89} settled the existence problem of IPBD for
block size four. For general block sizes, see the work of Dukes,
Lamken, and Ling~\cite{DukLamLin16} and of Dukes and
Lamken~\cite{DukLam19}. We use clique decomposition results of
Dukes, Lamken, and Ling~\cite{DukLamLin16} 
to give sufficient conditions for such a design to exist.
To prove optimality, we observe that the uncovered pairs form a
clique in the complement of the pairs graph. An extremal result
of Gubarev~\cite[Thm.~8.1]{Gub18} then can help us to shows that the design
attains the maximum capacity among all families of
$t=(\binom q2-\binom a2)/\binom k2$ channels of size $k$.

Finally, for two channels of size $k$, we determine the optimal
size of their intersection. For three such channels, we obtain
five ranges for $q/k$. In the first, every pair can be covered.
In the real relaxation, a $3$-cycle is optimal in the next two
ranges and a sunflower in the last two.

The paper is organized as follows. In Section~\ref{sec:formula},
we give the necessary definitions, derive the capacity formula,
and apply it to cycles and sunflowers. In Section~\ref{sec:pairs}, we consider channels
of size two and show how incomplete pairwise balanced designs
attain the resulting upper bound for larger channel sizes.
In Section~\ref{sec:large}, we prove our main result on
sunflowers with a core of size one. We consider two and three
channels in Section~\ref{sec:few} and conclude in
Section~\ref{sec:conclusion} with an open problem.

\section{The Capacity of a Sequence of Coloring Channels}\label{sec:formula}

\subsection{Preliminaries}
We first recall the notation and definitions will be used. 
We denote the integers and the positive integers by $\Z$ and
$\N$, respectively. For $q\in\N$, let $[q]=\{1,\ldots,q\}$,
and put $[0]=\varnothing$. For a finite set $S$ and
an integer $j\ge0$, let $\binom{S}{j}$ denote the family of
all $j$-subsets of $S$. We take $\binom{n}{j}=0$ for $j>n\ge0$. Throughout the paper, the alphabet is $[q]$,
where $q\ge2$. Unless otherwise specified, logarithms are natural. Let $\bx=x_1x_2\cdots x_n\in[q]^n$ be the transmitted sequence.
We identify a coloring channel with a nonempty set $F\subseteq[q]$.
The received sequence, denoted by $\bx_F$, is obtained from $\bx$
by deleting all occurrences of letters outside $F$. If $\bx$ is
transmitted over a sequence of coloring channels $\cF = \set{F_1,\ldots,F_t}$,
the receiver obtains the $t$-tuple $\bx_{\cF}\eqdef(\bx_{F_1},\ldots,\bx_{F_t})$.
We shall therefore also refer to the set family
$\cF=\{F_1,\ldots,F_t\}$ as the sequence of coloring channels.

Two distinct sequences $\bx,\by\in[q]^n$ are said to be
\emph{confusable} if $\bx_{\cF}=\by_{\cF}$. A \emph{reconstruction
code} for $\cF$ is a set of sequences, no two of which are
confusable. The largest possible size of such a code is the number
of distinct outputs~\cite[Sec.~II]{YuSch26}. Thus, the capacity of
$\cF$ is given by
\[
 \ccap(\cF)\eqdef\limsup_{n\to\infty}\frac{1}{n}
 \log_q\bigl|\{\bx_{\cF}\mid\bx\in[q]^n\}\bigr|.
\]
We call $q^{\ccap(\cF)}$ the \emph{growth} of $\cF$. For a fixed alphabet, maximizing
the growth is equivalent to maximizing the capacity. Following~\cite{YuSch26}, we define the \emph{pairs graph}
of $\cF$ to be the graph $G=(V,E)$ with $V=[q]$ and $E=\bigcup_{i=1}^t\binom{F_i}{2}$. Each edge $e=\{u,v\}\in E$ itself can be viewed as a coloring
channel of size two. We denote this
sequence of channels by $\mathcal I_G=\set{e:e\in E}$, and write
$\bx_G=(\bx_e)_{e\in E}$ and $A_G(n)=\{\bx_G\mid\bx\in V^n\}$. By the pairs graph reduction of~\cite{YuSch26}, we have
\[
 \ccap(\cF) = \ccap(G)\eqdef\ccap(\mathcal I_G)
 =\limsup_{n\to\infty}\frac1n\log_q|A_G(n)|.
\]

All graphs are finite, simple, and undirected. We write $V(G)$,
$E(G)$, and $\overline G$ for the vertex set, edge set, and
complement of $G$, respectively. We denote the complete graph. We use $\sqcup$ for disjoint union and $sK_1$ for
the graph consisting of $s$ isolated vertices.
We write $J\subseteq G$ if $J$ is a
subgraph of $G$, not necessarily induced. For $S\subseteq V(G)$,
let $G[S]$ be the subgraph induced by $S$ and put
$G-S=G[V(G)\setminus S]$ and $G-v=G-\{v\}$.
For distinct $u,v\in V(G)$, we write $uv$ for the pair
$\{u,v\}$. If $uv\notin E(G)$, then $G+uv$ denotes the graph
obtained by adding $uv$ to $G$. For $v\in V(G)$, let $N_G(v)$ denote the set of neighbors of $v$
and put $N_G[v]=N_G(v)\cup\{v\}$ and $d_G(v)=|N_G(v)|$. We denote
the maximum degree of $G$ by $\Delta(G)$.
For $S\subseteq V(G)$, write $N_S(v)=N_G(v)\cap S$ and
$d_S(v)=|N_S(v)|$.

\subsection{Counting the Channel Outputs}

Let us return to the two sequences $25314$ and $52314$.
Interchanging the adjacent letters $2$ and $5$ has no effect on
the received sequences. More generally, we may interchange any
two adjacent letters which are nonadjacent in the pairs graph. First we recall
the following definition from the theory of traces~\cite{Maz95}.

Let $G=(V,E)$ be a simple graph, and let $V^*$ denote
the set of all finite sequences over $V$, including the
empty sequence. Two sequences $\bx,\by\in V^*$ are
\emph{trace equivalent}, denoted by $\bx\sim\by$, if
one can be obtained from the other by a finite number
of interchanges of consecutive letters that are
nonadjacent in $G$. More precisely, each interchange
is of the form $\bu ab\bv \longleftrightarrow \bu ba\bv,~\{a,b\}\notin E,$
where $\bu,\bv\in V^*$ and $a,b\in V$ are distinct. An equivalence class under $\sim$ is called a
\emph{trace}. The \emph{trace monoid} associated with $G$ is $M_G\eqdef V^*/{\sim}$. We now establish a one-to-one correspondence between the length $n$ traces in \(M_G\) and the output tuples in \(A_G(n)\).

\begin{lemma}\label{lem:equiv}
Let $G=(V,E)$ be a graph without isolated vertices. For any two
sequences $\bx,\by\in V^n$, we have $\bx_G=\by_G$ if and only if
$\bx$ and $\by$ represent the same trace in $M_G$.
\end{lemma}

\begin{proof}
In the one direction, for any two sequences $\balpha,\bbeta$ belong in the same equivalent class in $M_G$ with the form: $\balpha \eqdef \bu ab\bv \sim \bu ba\bv \eqdef \bbeta,$ then \(\{a,b\}\notin E\). Hence no edge channel contains both \(a\) and \(b\). Therefore $\balpha_G = \bbeta_G$ and trace equivalent strings have identical channel outputs.

In the other direction, we show that any two strings with identical channel outputs have the same trace. We proceed by induction on \(n\). For \(n=0\) the statement is trivial. For \(n=1\), let \(\bx=a,\by=b\). Since \(G\) has no isolated vertices, there exists edge $e=\set{a,c}\in E$ such that $\bx_e = a = \by_e$. Then $a = b$, which implies $\bx = \by$ and $\bx \sim \by$.

Assume now \(n\ge 2\). Write $\bx=a\bx'$. Let the first occurrence of \(a\) in \(\by\) be $\by=\bu a \by'$, where \(\bu\) contains no \(a\). Then every symbol in \(\bu\) is nonadjacent to \(a\). Otherwise, Suppose some symbol \(b\) occurring in \(u\) satisfies $\{a,b\}\in E$. Then the first symbol of $\by_{\{a,b\}}$ is \(b\), whereas the first symbol of $\bx_{\{a,b\}}$ is \(a\), contradiction. Therefore \(a\) commutes with every letter of \(u\), we have $\bu a \by' \sim a\bu \by'$ in \(M_G\). Let $\widetilde \by=\bu \by'$. A straightforward verification shows that $\bx'_e = \widetilde \by_e$ for every edge \(e\in E\). By induction, $\bx' \sim \widetilde \by.$ Therefore $\bx=a\bx'
\sim a\widetilde \by \sim \by$.
\end{proof}

We shall use Lemma~\ref{lem:equiv} to count channel outputs. Let $T_n = |A_G(n)|$. The Lemma~\ref{lem:equiv} implies that \(T_n\) equals the number of traces of length \(n\) in \(M_G\). Define the general function $T_G(z)
=
\sum_{n\ge0}
T_n z^n$. Let $\operatorname{Ind}(G)$ denote the collection of independent
sets of $G$, including the empty set. The \emph{independence
polynomial} of $G$ is given by~\cite{Csi13,GutHar83}
\[
 \mu_G(z)\eqdef\sum_{S\in\operatorname{Ind}(G)}(-1)^{|S|}z^{|S|}.
\]

We introduce the well-known Cartier--Foata formula relates this polynomial to the
generating function of the number of traces and the estimation of the exponential rate of growth of $T_n$.

\begin{theorem}~\cite[Thm.~2.4]{CF69}, \cite{Abbes}\label{thm:CF formula}
For the trace monoid $M_G$, we have
\[
T_G(z)
=
\frac1{\mu_G(z)}.
\]
\end{theorem}

\begin{theorem}~\cite[Thm.~IV.7]{FlaSed09}\label{thm:Growth}
Let $f(z)=\sum_{n\ge 0}f_nz^n$ be analytic at the origin, and the coefficients of
$f$ are nonnegative. Define $R$ as its radius of convergence, i.e., $R := \sup \left\{
r \ge 0 \;:\;
f \text{ is analytic at all points of } 0\le z<r
\right\}$. Then $\limsup_{n\to\infty} f_n^{1/n}= 1/R$.
\end{theorem}

We now obtain the 
expression for the capacity of a sequence of coloring channels by the root of independence polynomial.

\begin{theorem}\label{thm:main}
Let $G$ be a graph on $q$ vertices without isolated vertices, and
let $r_G=\min\set{r>0:\mu_G(r)=0}$. Then
\[
 \ccap(G)=\log_q\frac{1}{r_G}.
\]
\end{theorem}

\begin{proof}
Since $T_G(z)$ is representable at the origin by a
series expansion that has non-negative coefficients, by Theorem~\ref{thm:Growth}, we have $R := \sup \left\{r \ge 0 \;:\;
f \text{ is analytic at all points of } 0\le z<r \right\} = \min\set{r>0:\mu_G(r)=0} \eqdef r_G$ and $\limsup_{n\to\infty} T_n^{1/n}= {1}/{r_G}$. Therefore $\ccap(G) = \limsup_{n\to\infty}
\frac{
\log_q T_n}{n}
=
\log_q\frac1{r_G}$.

\end{proof}

\subsection{Cycles and Sunflowers}

We first consider a sequence of coloring channels whose pairs graph
is a cycle. Bounds on the capacity of such a sequence were given
in~\cite[Thm.~12]{YuSch26}. In particular, the cycle of length four
was the only case left open in~\cite[Table~II]{YuSch26} for an
alphabet of size four. We give the exact capacity for all cycle
lengths.

\begin{theorem}\label{thm:cycle}
Let $C_n$ be a cycle on $n$ vertices. Then $\ccap(C_n)=\log_n\left(4\cos^2\left(\frac{\pi}{2n}\right)\right).$
\end{theorem}

\begin{proof}
By~\cite[Example~3.3]{ScottSokal05}, the roots of the independence polynomial $\mu_{C_n}(z)$ are
\[
 \frac{1}{4\cos^2\left(\frac{(2j+1)\pi}{2n}\right)},
 \qquad j=0,1,\ldots,\left\lfloor\frac n2\right\rfloor-1.
\]
In particular, its smallest positive zero is $r_{C_n}=\frac{1}{4\cos^2\left(\frac{\pi}{2n}\right)}$. The result now follows from Theorem~\ref{thm:main}.
\end{proof}

We next turn to sunflowers. Recall that a family of sets is a
\emph{sunflower} if the intersection of any two distinct sets is
the same set, called the \emph{core}. Removing the
core from each set leaves the pairwise disjoint \emph{petals}.
We denote by $\sun(k,p_1,\ldots,p_t)$ a sunflower with a core of
size $k$ and petals of sizes $p_1,\ldots,p_t$, respectively. The capacity of a sunflower with petals of equal size was found
in~\cite[Thm.~3]{YuSch26}. For our purposes we shall also need the
case in which the sizes of the petals are arbitrary.

\begin{theorem}\label{thm:two IC}
Let $k,p_1,\ldots,p_t\in\N$. Then $\ccap(\sun(k,p_1,\ldots,p_t))=\log_q\rho^*$, where $\rho^*>\max_{i\in[t]}\set{p_i}$ is the unique solution of $\sum_{i=1}^t\ln(\rho-p_i)-(t-1)\ln\rho-\ln k=0$.
In particular, for $t=2$ we have the same result in ~\cite[Thm.~4]{YuSch26},
\[
 \ccap(\sun(k,p_1,p_2))=
 \log_q\frac{k+p_1+p_2+\sqrt{(k+p_1+p_2)^2-4p_1p_2}}{2}.
\]
\end{theorem}

\begin{proof}
Let $f(z) = \mu_{\sun(k,p_1,\ldots,p_t)}(z)$, and $T_i$ be the number of independent set of size $i$ in $\sun(k,p_1,\ldots,p_t)$. Clearly the maximum independent set size is $t$. We have $T_0 = 1, T_1={k+\sum_{i=1}^tp_i}, T_i = \sum_{I\in {[t] \choose i}} \prod_{j\in I}p_j$ and $T_i=0$ for all $i\geq t+1$. Thus \[
f(z) = \sum_{i=0}^t(-1)^iT_iz^i = \prod_{i=1}^t(1-p_iz) - kz.
\]
Set $\rho = \frac{1}{r_G}$, then $\rho$ is the maximum positive root of $g(\rho) \eqdef k\rho^{t-1}-\prod_{i=1}^t(\rho-p_i)$. Define $p_{\max} = \max_{i\in[t]}\set{p_i}$, for any $\rho \in (p_{\max},+\infty)$, the root of $g(\rho)$ is exactly the root of $h(\rho) = \ln \frac{\prod_{i=1}^t(\rho-p_i)}{k\rho^{t-1}}=\sum_{i=1}^t \ln(\rho - p_i) -(t-1)\ln \rho -\ln k$.
By direct computing, we have $h'(\rho) = \sum_{i=1}^t \frac{1}{\rho - p_i} - \frac{t-1}{\rho} > \frac{t}{\rho} - \frac{t-1}{\rho} > 0$. Then $h(\rho)$ is a increasing function. In addition $h(\rho) \to -\infty$ for $\rho \to p_{\max}^+$, and $h(\rho) = +\infty$ for $\rho \to +\infty$. There exists one unique root of $h(\rho)$ in $(p_{\max},+\infty)$, say $\rho^*$, then we have $\ccap(\sun(k,p_1,\ldots,p_t)) = \log_q \rho^*$.

For $t=2$, the $\rho^*$ is the unique root of $(\rho-p_1)(\rho-p_2) = k\rho$ in the interval $[\max{p_1,p_2},+\infty)$, that is $\rho^*=\frac{k+p_1+p_2+\sqrt{(k+p_1+p_2)^2-4p_1p_2}}{2}$, we then complete the proof.
\end{proof}

\section{The Maximum Capacity of Coloring Channels}\label{sec:pairs}

We now turn to Problem~\ref{prob:max}. When $k=2$, every graph on $q$ vertices with $t$ edges can
be realized as its pairs graph. Thus, determining $c(q,2,t)$ is equivalent
to finding a graph of maximum capacity among all graphs on
$q$ vertices with $t$ edges. For $k\ge3$, however, the pairs
graph must be the union of $t$ cliques of size $k$, which may
share edges. Thus, a graph of maximum capacity need not be realizable as the pairs graph of any family of \(t\) coloring channels of size \(k\). We will provide the results for the both cases.

\subsection{Coloring Channels of Size Two}\label{sec:two-letters}

We begin with the case of $k=2$. For integers $0\le e<a<q$, the \emph{quasi-clique} $qc(a,e)$
is the graph on $[q]$ with edge set $ E(qc(a,e))\eqdef
 \binom{[a]}{2}\cup
 \bigl\{\{i,a+1\}:1\le i\le e\bigr\}$.
In other words, $qc(a,e)$ is obtained from a clique on $a$
vertices by adding a vertex adjacent to exactly $e$ vertices
of the clique, together with $q-a-1$ isolated vertices.
In particular, $qc(a,0)$ consists of a clique on $a$ vertices
and $q-a$ isolated vertices. Since every integer $0\le m<\binom{q}{2}$ can be written
uniquely as $m=\binom{a}{2}+e, 0\le e<a<q$, there is, up to isomorphism, a unique quasi-clique on $q$
vertices with $m$ edges. The following result of
Gubarev~\cite[Thm.~8.1]{Gub18} shows that the maximum capacity
is attained when the complement of the pairs graph is a quasi-clique. 
\begin{theorem}\cite[Thm.~8.1]{Gub18}\label{thm:extremal graph}
Let $q\ge2$, $a$, and $e$ be integers, where $0\le e<a$ and
$0\le\binom a2+e<\binom q2$. Then
\[
 c\left(q,2,\binom q2-\binom a2-e\right)
 =\ccap\bigl(\overline{qc(a,e)}\bigr).
\]
Furthermore, up to a permutation of the alphabet,
$\overline{qc(a,e)}$ is the unique optimal pairs graph,
with one exception. If $e=1$ and $q\ge a+2$, there are
exactly two optimal pairs graphs, whose complements are $ qc(a,1)$ and $K_a\cup K_2\cup\overline{K}_{q-a-2}$.
\end{theorem}

However Gubarev's work~\cite{Gub18} is currently available only as a preprint, for
completeness, we provide an alternative proof of this result in Appendix~\ref{app:quasi-clique}. 

We next give an explicit expression for the capacity. For $1\le t\le\binom q2$, write $\binom q2-t=\binom a2+e$,
where $0\le e<a$. The numbers of independent sets of size $i$ in
$\overline{qc(a,e)}$ are $T_0=1, T_1=q, T_i=\binom ai+\binom e{i-1}\quad(i\ge2)$.
Hence $\mu_{\overline{qc(a,e)}}(z)=(1-z)^a-z(1-z)^e-(q-a-1)z$.
Substituting $\rho=1/z$ and using Theorems~\ref{thm:main}
and~\ref{thm:extremal graph}, we obtain $c(q,2,t)=\log_q\rho^*$, where $\rho^*$ is the largest positive real root of
\[
 (\rho-1)^a-\rho^{a-e-1}(\rho-1)^e-(q-a-1)\rho^{a-1}=0 .
\]
This completes the solution of Problem~\ref{prob:max}
for $k=2$.

\subsection{Coloring Channels of Larger Sizes}

Suppose now that $k\ge3$. Let
$\cF=\{F_1,\ldots,F_t\}\subseteq\binom{[q]}{k}$, and let $G$
be its pairs graph. Each channel contributes a clique of size
$k$. Each $F_i$ contains $\binom{k}{2}$ pairs, of which at most $k-1$
contain a given symbol. Hence $\abs{E(G)}\leq t\binom{k}{2}, \Delta(G)\leq (k-1)t$. Since adding edges to the pairs graph cannot decrease the capacity.
Thus, whenever $t\binom{k}{2}\le\binom{q}{2}$, we have $c(q,k,t)\le c\left(q,2,t\binom{k}{2}\right)$.

When $t\binom{k}{2}>\binom{q}{2}$, we may instead ask whether
the channels can cover all pairs of letters, in which case the
capacity is one~\cite[Thm.~4]{BarWacYaa25}. This is always
possible when the alphabet is sufficiently small. Write
$\lambda(q,k,t)\eqdef q^{c(q,k,t)}$ for the maximum growth.
For the following result, fix $k\ge3$ and let $t\to\infty$,
where $q=q(t)$ and $t\le\binom qk$.

\begin{theorem}\label{thm:many-small}
Fix $k\ge3$. For all sufficiently large $t$,  if $q\le\sqrt{k(k-1)t}-\frac{k-3}{2}$, then $\lambda(q,k,t)=q$.
\end{theorem}

\begin{proof}
Since $t\le\binom{q}{k}$, we have $q\to\infty$ as
$t\to\infty$. By the assumption, $\frac{q}{k}\left\lceil\frac{q-1}{k-1}\right\rceil
 \le\frac{q(q+k-3)}{k(k-1)}\le t$.
Moreover, for sufficiently large $q$, $t \ge\frac{q(q+k-3)}{k(k-1)}\ge \frac{\binom{q}{2}}{\binom{k}{2}}+1$.
By using the paper of Caro and Yuster~\cite[Thm.~1.1]{CarYus98},
applied with $H=K_k$, all pairs of distinct letters can be covered by at most $\max\left\{
 \left\lceil\frac{q}{k}
 \left\lceil\frac{q-1}{k-1}\right\rceil\right\rceil,
 \left\lceil\frac{\binom{q}{2}}{\binom{k}{2}}\right\rceil+1
 \right\}$
channels. Thus, every pair of distinct letters can be covered by at most $t$ channels
of size $k$. Adding further distinct channels if necessary,
we obtain a family $\cF$ of size $t$ whose pairs graph
is $K_q$. Hence $\lambda(q,k,t)=q$.
\end{proof}

\subsection{Optimality of Incomplete Block Designs}

Suppose that an
optimal graph on $q$ vertices with $t\binom{k}{2}$ edges can be
decomposed into $t$ edge-disjoint cliques of size $k$. Taking
the vertex sets of these cliques as our channels, we attain the maximum capacity. We next describe a class of parameters for which
such a decomposition exists. A \emph{$K_k$-decomposition} of a graph $G$ is a collection
$\{H_1,\ldots,H_s\}$ of edge-disjoint copies of $K_k$ in $G$ such
that $E(G)=\bigcup_{i\in[s]}E(H_i)$. Here
$s=|E(G)|/\binom{k}{2}$. We say that $G$ is \emph{$K_k$-divisible}
if $k-1$ divides the degree of every vertex and $\binom{k}{2}$
divides $|E(G)|$. 

We are particularly interested in the graph $K_q\setminus K_a$,
obtained from $K_q$ by deleting all the edges of a clique on
$a$ vertices. A $K_k$-decomposition of this graph is equivalent
to an incomplete pairwise balanced design (IPBD) with block
size $k$ and a hole of size $a$. Observe that each letter outside the hole occurs in exactly
$(q-1)/(k-1)$ channels, and $ q\ge (k-1)a+1$.
Dukes, Lamken, and Ling~\cite{DukLamLin16} showed that,
for sufficiently large $q$, an IPBD exists, provided that the necessary divisibility
conditions are satisfied.

\begin{theorem}\cite[Thms.~1.6, 1.7]{DukLamLin16}
\label{thm:decomposition}
Fix $k\ge3$ and $\varepsilon>0$. For all sufficiently large
$q$ and all integers $1\le a<q$, the graph $K_q\setminus K_a$
admits a $K_k$-decomposition if it is $K_k$-divisible and $q>(k-1+\varepsilon)a$.
\end{theorem}

Combining Theorems~\ref{thm:extremal graph}
and~\ref{thm:decomposition}, we obtain the following result
on the optimality of incomplete pairwise balanced designs.

\begin{theorem}\label{thm:uniform}
Let $k\ge3$ and $1\le a<q$ be integers satisfying $t\binom{k}{2}=\binom{q}{2}-\binom{a}{2}$. If $K_q\setminus K_a$ admits a $K_k$-decomposition, then $c(q,k,t)=-\log_q z_*$,
where $z_*$ is the unique minimum solution in $(0,1)$ of $(1-z)^a=(q-a)z$.
Furthermore, a family of $t$ coloring channels of size $k$
attains this capacity if and only if it forms an IPBD with
a hole of size $a$.

In particular, fix $k\ge3$ and $\varepsilon>0$.
For all sufficiently large $q$, if there exists a positive
integer $a$ such that $\binom{a}{2}=\binom{q}{2}-t\binom{k}{2}, q\equiv a\equiv1\pmod{k-1}$
and $ \sqrt{k(k-1)}\sqrt t
 <q\le
 \left(\sqrt{\frac{(k-1)^3}{k-2}}-\varepsilon\right)\sqrt t$
then such an IPBD exists and attains the maximum capacity.
\end{theorem}

\begin{proof}
Let $\cF\subseteq\binom{[q]}{k}$ be a family of $t$ coloring
channels, and let $G$ be its pairs graph. Since each channel
covers $\binom{k}{2}$ pairs, we have $|E(G)|\le t\binom{k}{2}
 =\binom{q}{2}-\binom{a}{2}$. By Theorem~\ref{thm:extremal graph} with $e=0$ and the
equality characterization in Appendix~\ref{app:quasi-clique}, $\ccap(\cF)=\ccap(G)\le\ccap(K_q\setminus K_a)$ with equality if and only if $G$ is isomorphic to
$K_q\setminus K_a$.

Every independent set of $K_q\setminus K_a$ is either
a subset of the hole or a singleton outside the hole.
Hence $\mu_{K_q\setminus K_a}(z)=(1-z)^a-(q-a)z$. Since this polynomial is strictly decreasing on $[0,1]$
and changes sign on this interval, Theorem~\ref{thm:main}
gives $\ccap(K_q\setminus K_a)=-\log_q z_*$. The characterization of the optimal families follows immediately from the equality conditions.

Finally, we have $k(k-1)t=q(q-1)-a(a-1)
\le q(q-1)<q^2$ and
\begin{align*}
 \frac{a^2}{q^2}=1-\frac{k(k-1)t}{q^2}-\frac{q-a}{q^2}<1-\frac{k(k-1)}
 {\left(\sqrt{\frac{(k-1)^3}{k-2}}
 -\varepsilon\right)^2} <\frac{1}{(k-1)^2}.
\end{align*}
Hence $q>(k-1+\delta)a$ for some constant $\delta>0$
depending only on $k$ and $\varepsilon$.
Since $q\equiv a\equiv1\pmod{k-1}$, both $q-a$ and
$q-1$ are divisible by $k-1$. Theorem~\ref{thm:decomposition} implies that $K_q\setminus K_a$ has a $K_k$-decomposition.
\end{proof}

The restriction to $e=0$ for an exact decomposition is necessary.
If $0<e<a$, the vertices of the $a$-clique in $qc(a,e)$ have degrees
$q-a$ and $q-a-1$ in its complement. Both values occur, so $k-1\ge2$
cannot divide both.

\section{Optimality of Sunflowers with a Core of Size One}\label{sec:large}

For a large alphabet, the inequality $c(q,k,t)\le c\left(q,2,t\binom{k}{2}\right)$ may be strict. For example, let $k\ge3$ and $q=1+t\binom{k}{2}$.
By Section~\ref{sec:two-letters} and the equality conditions in
Appendix~\ref{app:quasi-clique}, the unique optimal graph on
$q$ vertices with at most $t\binom{k}{2}$ edges is a star.
Since a star contains no triangle, it cannot be the pairs graph
of a family of channels of size $k$. We will study the set family $\cF = \set{F_i:i\in [t]}$ in the more general setting in which the $\abs{F_i} = k_i \leq K$, for each $i\in[t]$. Suppose we choose one letter to appear in all $t$ channels.
For each $i\in[t]$, we choose the remaining $k_i-1$ letters of
the $i$th channel so that none of them appears in any of the other
channels. This is possible whenever the alphabet contains at least
$1+\sum_{i=1}^t(k_i-1)$ letters. The resulting family is a sunflower
with a core of size one. Our main result shows that, for sufficiently
many channels of bounded size, this choice is optimal.

\begin{theorem}\label{thm:eventual-sunflower}\label{cor:bounded-channel-sizes}
Fix an integer $K\ge 2$, and let $\cF=\{F_1,\ldots,F_t\}$ be a
family of coloring channels over $[q]$, where
$2\le |F_i|=k_i\le K$ for all $i\in[t]$. Denote
$p_i\eqdef k_i-1$, and let $z_*$ be the unique solution of
\[
 \prod_{i=1}^t(1-p_i z)=z,\qquad 0<z<\min_{i\in[t]}\{1/p_i\}.
\]
If $t\ge\max\{2^{14},2^{K-1}\}$ and
$q\ge 1+\sum_{i=1}^t p_i$, then $ q^{\ccap(\cF)} \leq \frac{1}{z_*}$, with equality if and only if $\cF$ is a sunflower
$\sun(1,p_1,\ldots,p_t)$. In particular, if $k_i=k$, then for any $q\geq 1+(k-1)t$, the optimal family is $\sun(1,p_1,\ldots,p_t)$.
\end{theorem}

In particular, if $k_i=k$ for all $i\in[t]$, the condition on
the alphabet size becomes $q\ge 1+(k-1)t$. In the pairs graph
of the sunflower, the letter in the core is adjacent to $(k-1)t$
other letters. This is the largest possible degree of a vertex
in the pairs graph of any $t$ coloring channels of size $k$.

\subsection{Bounds on the Capacity in Terms of the Maximum Degree}

We shall use the following lemma to derive an upper bound
on the capacity in terms of the maximum degree of the pairs
graph. For $w\in V(G)$, let $N_G(w)$ denote the set of neighbors of $w$
and let $N_G[w]=N_G(w)\cup\{w\}$. By partitioning the independent sets of $G$ according to whether
they contain $w$ gives the following deletion identity
\[
 \mu_G(z)=\mu_{G-w}(z)-z\mu_{G-N_G[w]}(z).
\]
Since $G-N_G[w]$ is an induced subgraph of $G-w$, the following
lemma by Scott and Sokal~{\cite[Cor.~5.3]{ScottSokal05}} allows us to bound the ratio of the two independence
polynomials on the right-hand side.

\begin{lemma}
\label{lem:deletion-messages}
Let $G$ be a graph and let $s>0$. Suppose that there exist
real numbers $0<y_w<1$, $w\in V(G)$, such that
\begin{equation}\label{eq:deletion-criterion}
 s\le y_w\prod_{a\in N_G(w)}(1-y_a)
 \qquad\text{for all }w\in V(G).
\end{equation}
Then, for every induced subgraph $J$ of $G$, $|\mu_J(z)|\ge\mu_J(s)>0$ whenever $|z|\le s$. Moreover, for every $Y\subseteq V(J)$, $\frac{\mu_J(s)}{\mu_{J-Y}(s)}
 \ge\prod_{w\in Y}(1-y_w)$.
\end{lemma}

We can now bound the capacity of a sequence of coloring channels
using only the maximum degree of its pairs graph. For a related
upper bound, see~\cite[Cor.~11.3(a)]{Gub18}.

\begin{theorem}\label{thm:cap-maxdegree}
Let $G$ be a graph on $q$ vertices with maximum degree $\Delta\ge3$. Then
\[
 \frac{\Delta}{\log\Delta}\le q^{\ccap(G)}
 \le \frac{(\Delta+1)^{\Delta+1}}{\Delta^\Delta}<e(\Delta+1).
\]
In particular, $\ccap(G)=\log_q\Delta+o(1)$ as $q\to\infty$.
\end{theorem}
\begin{proof}
For the lower bound take a star $S=K_{1,\Delta}$ in $G$. At
$z=(\log\Delta)/\Delta$, we have $\mu_S(z)=(1-z)^\Delta-z
 \le e^{-\Delta z}-z=\frac{1-\log\Delta}{\Delta}\le0$.
Thus $r_S\le z$, and monotonicity gives $q^{\ccap(G)}\ge1/r_S\ge1/z$.

For the upper bound, take $y_w=y=1/(\Delta+1)$ for every vertex
and put $s=y(1-y)^\Delta$. Lemma~\ref{lem:deletion-messages} gives
$r_G>s$, so $q^{\ccap(G)}<1/s=(\Delta+1)(1+1/\Delta)^\Delta<e(\Delta+1)$.
See also~\cite[Cor.~11.3(a)]{Gub18}. The asymptotic formula follows by taking logarithms to base $q$.
\end{proof}

 The following corollary shows that we can always construct a set family attaining the largest feasible maximum degree suffices for asymptotic optimality. 

\begin{corollary}\label{cor:degree}
Fix $k\ge2$ and let $\Delta=\min\{q-1,(k-1)t\}$. Let
$\cF\subseteq\binom{[q]}{k}$ be a family of $t$ coloring channels
with pairs graph $G$. If $\Delta(G)=\Delta$, then $\ccap(\cF)=(1-o(1))c(q,k,t)$,
as $t\to\infty$. Furthermore, there exists such a family for every
choice of admissible parameters.
\end{corollary}

\begin{proof}
For any set family $\cH$ with pair graph $H$, we have $\Delta(H)\leq\min\{q-1,(k-1)t\}=\Delta$. Since $t\leq {q\choose k}$, we have $q\to \infty$ as $t\to \infty$. By Theorem~\ref{thm:cap-maxdegree}, we have $c(q,k,t) \leq (1+o(1))\log_q \Delta$.
Since the pair graph of $\cF$ contains $K_{1,\Delta}$,
the monotonicity of capacity gives $\ccap(\cF)\geq\ccap(K_{1,\Delta}) = (1-o(1))\log_q \Delta$. We conclude that $\ccap(\cF) = (1-o(1))c(q,k,t)$.

Next we show the existence. Define $s=\lceil\Delta/(k-1)\rceil$. We partition
$\set{2,\ldots,\Delta+1}$ into $s$ sets
$B_1,\ldots,B_s$, with $\abs{B_i}$ of size $k-1$ for $i\in [s-1]$, and enlarge $B_s$ to size $k-1$ by adding arbitrary elements
from $\bigcup_{i=1}^{s-1}B_i$ if possible. We construct $\cF$ by union $\bigl\{\{1\}\cup B_i:i\in[s]\bigr\}$
and arbitrary $t-s$ distinct $k$-subsets of $[q]$. Clearly, the pair graph $G$ of $\cF$
satisfies $ \Delta(G)=d_G(1)=\Delta$.
\end{proof}

\subsection{Proof of Theorem~\ref{thm:eventual-sunflower}}

For fixed $k$ and $q\ge 1+(k-1)t$, Corollary~\ref{cor:degree}
shows that a sunflower with a core of size one is asymptotically
optimal. It remains to show that, for all sufficiently large $t$,
any other family has strictly smaller capacity. In particular, we
have to distinguish between a sunflower and a family whose maximum
degree is only one less than that of the sunflower. We now return to channels of sizes $k_1,\ldots,k_t$. 

\begin{proof}[Proof of Theorem~\ref{thm:eventual-sunflower}]
Let $G_0$ be the pairs graph of $\cF$, $G=G_0[\bigcup_i F_i]$, and
$D=\sum_{i\in [t]} p_i$. Deleting unused letters does not change the capacity, then $G$ and $G_0$ have the same growth. Hence $q^{\ccap(\cF)}=1/r_G$ by Theorem~\ref{thm:main}. For every $v\in V(G)$, $d_G(v)=\left|\bigcup_{i:v\in F_i}(F_i\setminus\{v\})\right|
 \le\sum_{i:v\in F_i}p_i\le D$, with $d_G(v)=D$ if and only if $\cF$ is a sunflower with core $\{v\}$.
Such a family exists since $q\ge D+1$, and in the sunflower case $G=\sun(1,p_1,\ldots,p_t)$,
\[
 \mu_G(z)=\prod_{i=1}^t(1-p_i z)-z,
\]
and $r_G=z_*$, where $z_*$ is the unique root of $\mu_G(z)=0$ in the interval $(0,1/\max_i p_i)$.

We have shown that $r_G=z_*$ whenever $\cF$ is a sunflower
with a core of size one.  It remains to show
that $r_G>z_*$ for every other family. Since $\Delta(G)=D$
if and only if $\cF$ is a sunflower with a core of size one,
it suffices to prove the contrapositive claim, that is $r_G\le z_*$ implies $\Delta(G)=D$. The proof consists of two steps. First, we partition $V(G)$ into two sets $W$ and $U$.
Using the deletion identity for the independence polynomial
at $r_G$, we show that
\[
    \sum_{w\in U}e^{-b(D-d_W(w))}\ge 1,
\]
where $d_W(w)$ denotes the number of neighbors of $w$ in $W$
and $b>0$ will be specified below. A single vertex $w\in U$ with $d_W(w)=D$ contributes $1$
to the above sum. In the second step, we show that if every
vertex in $U$ has fewer than $D$ neighbors in $W$, then
their total contribution is strictly less than $1$.
This forces $d_W(w)=D$ for some $w\in U$, as desired.

\noindent\emph{Step 1. A lower bound on the exponential sum.}

We first establish several estimates for the two steps
of the proof. The bound on $z_*^2|E(G)|$
in~\eqref{eq:partition-size} will control the cumulative
change in the independence polynomial as edges are added.
The estimates in~\eqref{eq:partition-bt} will be used
in the final counting argument.

Now suppose $r_G\le z_*$. Define $p=\log_2t$ and $b=z_*(1-12pz_*)$. Then $t\le D\le pt$. Since
$t\ge\max\{2^{14},2^{K-1}\}$, we have $p\ge14$ and
$1\le p_i\le K-1\le p$ for every $i\in[t]$. We also have $z_*=\prod_{i=1}^t(1-p_i z_*)
 \le \exp\left(-z_*\sum_{i=1}^t p_i\right)
 =e^{-Dz_*}$ by the inequality $1-x\le e^{-x}$.
Since $D\ge t$, it follows that $(tz_*)e^{tz_*}
 \le (tz_*)e^{Dz_*}
 \le t
 <(\ln t)e^{\ln t}$.
By the strict monotonicity of $xe^x$ on $[0,\infty)$,
we have $tz_*<\ln t$. Consequently,
\[
 pz_*<\frac{p\ln t}{t}
 =\frac{p^2\ln 2}{2^p}
 \le\frac{14^2\ln 2}{2^{14}}
 <\frac1{120},
\]
where the second inequality follows from the fact that
$p^2/2^p$ is decreasing for $p\ge14$. Thus $b=z_*(1-12pz_*)
 >z_*\left(1-\frac{12}{120}\right)
 =\frac9{10}z_*$.
Furthermore, since $p\ge14$ and $\ln 2<3/4$, we have $\frac{3}{4}e^{(3/4-\ln 2)p}
 \ge\frac{3}{4}e^{14(3/4-\ln 2)}>1$.
It follows that
\[
 (Dz_*)e^{Dz_*}
 \le D\le pt
 =p e^{p\ln 2}
 <\frac{3p}{4}e^{3p/4}.
\]
Again, by the strict monotonicity of $xe^x$, we obtain $Dz_*<\frac{3p}{4}$.

Using $(p_i-1)(p_i-p)\le0$, i.e., $p_i^2\le(p+1)p_i-p$, and $((p+2)D-2pt)^2\ge0$, i.e., $(p+2)D-pt\le\frac{(p+2)^2D^2}{4pt}$, we obtain
\begin{align}
 z_*^2|E(G)|
 &\le\frac{z_*^2}{2}\sum_{i=1}^t p_i(p_i+1) \leq \frac{z_*^2}{2} \sum_{i=1}^t\bigl((p+2)p_i-p\bigr)
 =\frac{z_*^2}{2}\bigl((p+2)D-pt\bigr)\notag\\
 &\le\frac{(p+2)^2(Dz_*)^2}{8pt}
 <\frac{9p(p+2)^2}{128\cdot2^p}<\frac1{60}.
 \label{eq:partition-size}
\end{align}

We shall also use
\begin{equation}\label{eq:partition-bt}
 bD+\tfrac54bt>p\ln 2+1,~bt>\ln 2.
\end{equation}
Indeed, $-\ln(1-u)\le u+u^2$ for $0\le u\le1/2$, then \begin{align*}
 -\ln z_*
 &=-\sum_{i=1}^t\ln(1-p_i z_*)\le\sum_{i=1}^t(p_i z_*+p_i^2z_*^2)\\
 &\le Dz_*+pDz_*^2=bD+13pDz_*^2<bD+10p^2z_*,
\end{align*}
the last inequality comes from $Dz_*<\frac{3p}{4}$. Moreover, since $p\ge14$, we have $\frac{10p^2}{t}
 =\frac{10p^2}{2^p}
 \le\frac{10\cdot14^2}{2^{14}}
 <\frac18$.
Thus, using $\ln u\le u-1$ for $u>0$ and $b>\frac{9}{10}z_*$,
we obtain
\begin{align*}
 p\ln 2+1
 &=\ln(tz_*)+1-\ln z_*\le tz_*-\ln z_*\\
 &<bD+(t+10p^2)z_*<bD+\frac98tz_*<bD+\frac54bt.
\end{align*}

Since $D\le pt$, it follows that $p\ln 2+1
 <bD+\frac54bt
 \le\left(p+\frac54\right)bt.$
Consequently, $bt>\frac{p\ln 2+1}{p+5/4}>\ln 2$.

Now we partition the vertex set $V(G)$ into two parts. For each $S\subseteq V(G)$, define $\Phi(S)\eqdef b|E(G[S])|-|S|$.
We choose $W\subseteq V(G)$ minimizing $\Phi(W)$, and set
$U=V(G)\setminus W$. For every $w\in V(G)$, let
$N_W(w)=N_G(w)\cap W$ and $d_W(w)=|N_W(w)|$. For any $w\in W$, deleting $w$ from $G[W]$ removes exactly
$d_W(w)$ edges. By the minimality of $\Phi(W)$, we have $0\le\Phi(W\setminus\{w\})-\Phi(W)
 =1-bd_W(w)$.
Similarly, for any $w\in U$, adding $w$ to $W$ introduces
exactly $d_W(w)$ edges. Hence $0\le\Phi(W\cup\{w\})-\Phi(W)
 =bd_W(w)-1$.
Consequently,
\begin{equation}\label{eq:partition-cut}
 bd_W(w)\le1\quad(w\in W),\text{ and }
 bd_W(w)\ge1\quad(w\in U).
\end{equation}

Let $s=\min\{z>0:\mu_J(z)=0\text{ for some }J\subseteq G\}$.
Then $s\le r_G\le z_*$ and $\mu_J(s)\ge0$ for every $J\subseteq G$. We claim that adding a vertex or an edge cannot increase
the value of the independence polynomial at $z=s$.

Indeed, adding an isolated vertex to $J$ gives $\mu_{J\sqcup K_1}(s)
 =(1-s)\mu_J(s)\le\mu_J(s)$.
Moreover, if $J'=J+uv\subseteq G$ with $uv\notin E(J)$,
then counting the independent sets of $J$ containing both
$u$ and $v$ gives $\mu_J(s)-\mu_{J'}(s)
 =s^2\mu_{J'-(N_{J'}[u]\cup N_{J'}[v])}(s)\ge0$.
Since $J'$ can be obtained from any subgraph $J\subseteq J'$
by successively adding isolated vertices and edges, we obtain
\[
 \mu_{J'}(s)\le\mu_J(s),
 \qquad J\subseteq J'\subseteq G.
\]

By the definition of $s$, there exists a subgraph
$H_0\subseteq G$ such that $\mu_{H_0}(s)=0$. Hence $0\le\mu_G(s)\le\mu_{H_0}(s)=0$,
which implies that $s=r_G$. Furthermore, comparing $J$ with
$\abs{V(J)}$ vertex empty graph gives
$\mu_J(s)\le(1-s)^{|V(J)|}$. Consequently, $0=\mu_G(s)\le\mu_{J'}(s)\le\mu_J(s)
 \le(1-s)^{|V(J)|},~\text{ for }J\subseteq J'\subseteq G.$

 Since $0<s = r_G\le z_*$, we have $ -\ln(1-s)
 =\int_0^s\frac{1}{1-x}\,\mathrm{d}x
 \le\frac{s}{1-s}
 \le\frac{z_*}{1-z_*}$.
Moreover, since $b>9z_*/10$ and $z_*<1/120$, we obtain $\frac{2z_*}{b(1-z_*)}
 <\frac{20}{9(1-z_*)}
 <\frac{20}{9}\cdot\frac{120}{119}
 <\ln 10$.
Consequently,
if $J'=J+uv\subseteq G[W]$, then by~\eqref{eq:partition-cut},
$|N_{J'}[u]\cup N_{J'}[v]|\le d_{J'}(u)+d_{J'}(v)\le2/b$.
Thus we have
\[
 0\le\frac{\mu_J(s)-\mu_{J'}(s)}{(1-s)^{|V(J)|}}
 \le s^2(1-s)^{-2/b}
 \le s^2\exp\left(\frac{2z_*}{b(1-z_*)}\right)<10s^2.
\]
Let $J'\subseteq G[W]$ and write
$E(J')=\{e_1,\ldots,e_m\}$, where $m=|E(J')|$.
For $0\le i\le m$, define $J_i=(V(J'),\{e_1,\ldots,e_i\})$. 
Then $J_0$ is an edgeless graph, $J_m=J'$, and
$\mu_{J_0}(s)=(1-s)^{|V(J')|}$. Since $J_i=J_{i-1}+e_i$, we have
$0\le
 \frac{\mu_{J_{i-1}}(s)-\mu_{J_i}(s)}
 {(1-s)^{|V(J')|}}
 \le 10s^2 \text{ for every }i\in[m]$.
By summing over $i\in[m]$ and ~\eqref{eq:partition-size}, we obtain
\begin{align*}
 1-\frac{\mu_{J'}(s)}{(1-s)^{|V(J')|}}
 =\sum_{i=1}^m
 \frac{\mu_{J_{i-1}}(s)-\mu_{J_i}(s)}
 {(1-s)^{|V(J')|}}\le 10s^2|E(J')|\le 10z_*^2|E(G)|<\frac16.
\end{align*}

Consequently, for $J'=J+uv\subseteq G[W]$,
\begin{equation}\label{eq:partition-log}
 \ln\frac{\mu_J(s)}{\mu_{J'}(s)}
 \le\frac{\mu_J(s)-\mu_{J'}(s)}{\mu_{J'}(s)} = \frac{\mu_J(s)-\mu_{J'}(s)}{(1-s)^{|V(J')|}} \cdot \frac{(1-s)^{|V(J')|}}{\mu_{J'}(s)}
 \le 12s^2.
\end{equation}

We now use the fact that $\mu_G(s)=0$. Since $\mu_{G[W]}(s)>0=\mu_G(s)$, write $U=\{w_1,\ldots,w_h\}$,
$h\ge1$, with $d_W(w_1)\ge\cdots\ge d_W(w_h)$.
Let $J_0=G$ and $J_j=J_{j-1}-w_j$. Since
$G[W\setminus N_W(w_j)]\subseteq J_{j-1}-N_{J_{j-1}}[w_j]$,
the deletion identity gives
\begin{align}
 0<\mu_{G[W]}(s)
 &=\sum_{j=1}^h\bigl(\mu_{J_j}(s)-\mu_{J_{j-1}}(s)\bigr)\notag\\
 &=s\sum_{j=1}^h\mu_{J_{j-1}-N_{J_{j-1}}[w_j]}(s)
 \le s\sum_{w\in U}\mu_{G[W\setminus N_W(w)]}(s).
 \label{eq:partition-sum}
\end{align}

In view of~\eqref{eq:partition-sum}, it suffices to show
that, for every $w\in U$,
\[
e^{-b(D-d_W(w))} \ge \frac{s\mu_{G[W\setminus N_W(w)]}(s)}
         {\mu_{G[W]}(s)}.
\]
To obtain this bound, we compare $G[W]$ with a spanning
subgraph in which the neighbors of $w$ in $W$ form a
disjoint union of cliques. Fix $w\in U$. We can partition $N_W(w)=\bigsqcup_{i=1}^t C_i$ into disjoint parts with
$C_i\subseteq F_i\cap W$ and $C_i=\varnothing$ if $w\notin F_i$.
Let $c_i=|C_i|$ and
$J=G[W\setminus N_W(w)]\sqcup\bigsqcup_i G[C_i]$.
Each $C_i$ induces a clique. Hence by definition of independence polynomial, we have $\mu_J(s)=\mu_{G[W\setminus N_W(w)]}(s)\prod_i(1-c_i s)$. Since $0\le c_i\le p_i\le p$, for every $i$ with $w\in F_i$,
we have $\binom{p_i}{2}-\binom{c_i}{2}
 =\frac{(p_i-c_i)(p_i+c_i-1)}{2}
 \le p(p_i-c_i)$.
For every $i$ with $w\notin F_i$, we have $c_i=0$, and hence $\binom{p_i+1}{2}
 =\frac{p_i(p_i+1)}{2}
 \le pp_i=p(p_i-c_i)$.
Consequently,
\begin{align*}
 |E(G[W])\setminus E(J)|
 \le\sum_{i:w\in F_i}
 \left(\binom{p_i}{2}-\binom{c_i}{2}\right)
 +\sum_{i:w\notin F_i}\binom{p_i+1}{2}\le p\sum_{i=1}^t(p_i-c_i)=p(D-d_W(w)).
\end{align*}

Using~\eqref{eq:partition-log}, $s\le z_*=\prod_i(1-p_i z_*)$, and
$(1-p_i z_*)/(1-c_i z_*)\le e^{-(p_i-c_i)z_*}$, we obtain
\begin{align*}
 \frac{s\mu_{G[W\setminus N_W(w)]}(s)}{\mu_{G[W]}(s)}& = 
\frac{s}{\prod_i(1-c_i s)}
\frac{\mu_J(s)}{\mu_{G[W]}(s)}  \le\frac{s\exp\bigl(12s^2m\bigr)}{\prod_i(1-c_i s)}\\
&\le\frac{s\exp\bigl(12ps^2(D-d_W(w))\bigr)}{\prod_i(1-c_i s)}\le\exp\bigl(12pz_*^2(D-d_W(w))\bigr)
  \prod_i\frac{1-p_i z_*}{1-c_i z_*}\\
  &\leq \exp\bigl((12pz_*^2-z_*)(D-d_W(w))\bigr)
 \le e^{-b(D-d_W(w))}.
\end{align*}

Substituting the resulting bound into
\eqref{eq:partition-sum} gives
\begin{equation}\label{eq:partition-target}
 e^{bD}\le\sum_{w\in U}e^{b d_W(w)}.
\end{equation}

\noindent\emph{Step 2. Forcing a vertex of degree $D$.}

We now show that~\eqref{eq:partition-target}
can hold only if $d_W(w_1)=D$.
The main difficulty is to rule out the possibility
that several vertices of smaller degree together
contribute at least $e^{bD}$ to the sum.
Define $a_j=bd_W(w_j)$, so~\eqref{eq:partition-cut} yields that $a_1\ge\cdots\ge a_h\ge1$. To exploit the restrictions on the channel sizes,
we assign weight $e^{a_j}$ to each edge joining $w_j$
to a vertex in $W$. Counting these weighted edges
by channel gives an upper bound on
$\sum_{j=1}^h a_j e^{a_j}$.

By the definition of the pairs graph, for every $j\in[h]$, $N_W(w_j)=\bigcup_{i:w_j\in F_i}(F_i\cap W)$,
and hence $d_W(w_j)\le\sum_{i:w_j\in F_i}|F_i\cap W|$.
We then obtain
\begin{align}
 \sum_{j=1}^h a_j e^{a_j}
 =b\sum_{j=1}^h d_W(w_j)e^{a_j}\le b\sum_{j=1}^h
 \sum_{i:w_j\in F_i}|F_i\cap W|e^{a_j}=b\sum_{i=1}^t|F_i\cap W|
 \sum_{j:w_j\in F_i}e^{a_j}.
 \label{eq:partition-count}
\end{align}

Our goal is to bound $\sum_j e^{a_j}$.
To recover this sum from the weighted sum
in~\eqref{eq:partition-count}, we shall add
$\sum_j(1-a_j)e^{a_j}$ to both sides of the resulting
inequality. This leads to terms of the form
$(1+u-a)e^a$, for which we use the following estimate.
For $a\ge1$ and $u\ge0$, we have
\begin{equation}\label{eq:partition-tangent}
 e^a(1+u-a)\le\max_{v\ge1}e^v(1+u-v)
 =\begin{cases} eu,&0\le u\le1,\\ e^u,&u\ge1\end{cases}
 \le e^u\min\{1,eu\}.
\end{equation}
In particular, $e^a(1+u-a)=e^u$ if and only if $a=u$. Let $f(u)=\max_{1\le r\le h}(u+1-r)\sum_{j=1}^r e^{a_j}$ and put
\[
 x=bt,\qquad y=\frac{b(D-t)}{p-1},\qquad X=bD=x+(p-1)y.
\]
For $r_i=|F_i\cap U|$ we have
$|F_i\cap W|\sum_{j:w_j\in F_i}e^{a_j}
\le(p_i+1-r_i)\sum_{j=1}^{r_i}e^{a_j}\le f(p_i)$.
The convexity of $f$ and~\eqref{eq:partition-count} give
\begin{align*}
 \sum_{j=1}^h a_j e^{a_j}
 &\le b\sum_{i=1}^t f(p_i)
 \le b\sum_{i=1}^t\left(\frac{p-p_i}{p-1}f(1)+\frac{p_i-1}{p-1}f(p)\right)\\
 &=(x-y)f(1)+yf(p)
 =(X-\ell y)e^{a_1}+(p-\ell)y\sum_{j=2}^{\ell+1}e^{a_j},
\end{align*}
where $f(1)=e^{a_1}$ and $\ell+1$ attains the maximum in $f(p)$,
so $0\le \ell<p$. We now return to the exponential sum
in~\eqref{eq:partition-target}.
After adding $\sum_j(1-a_j)e^{a_j}$ to both sides of the
last inequality, we may discard the terms
$(1-a_j)e^{a_j}$ with $j>\ell+1$, since $a_j\ge1$ by~\eqref{eq:partition-cut}.
Applying~\eqref{eq:partition-target}
and~\eqref{eq:partition-tangent}, we obtain
\begin{align}
 e^X = e^{bD}&\le\sum_{j=1}^h e^{a_j} = \sum_{j=1}^h a_je^{a_j} +\sum_{j=1}^h (1-a_j)e^{a_j} 
 \le e^{a_1}(1+X-\ell y-a_1)
     +\sum_{j=2}^{\ell+1} e^{a_j}(1+(p-\ell)y-a_j)\notag\\
 &\le e^{X-\ell y}+\ell e^{(p-\ell)y}\min\{1,e(p-1)y\}.
 \label{eq:partition-m}
\end{align}

We shall show that~\eqref{eq:partition-m} forces $\ell y=0$.
Indeed, if $\ell y>0$, then the first term on the
right-hand side of~\eqref{eq:partition-m} falls short
of $e^X$ by $e^X(1-e^{-\ell y})$.
It therefore suffices to show that the second term
is strictly smaller than this difference.

We claim that, for $y>0$, $e^{-x}\min\{1,e(p-1)y\}<1-e^{-y}$.
By~\eqref{eq:partition-bt}, we have $x>\ln 2$ and $(p-1)y+\tfrac94x
    =bD+\tfrac54bt
    >p\ln 2+1$.
For $0<y\le1/(p-1)$, it follows that
$x>\tfrac49p\ln 2$. Hence $e^{-x}e(p-1)y
 <e(p-1)2^{-4p/9}y
 \le13e\cdot2^{-56/9}y
 <\frac y2
 \le1-e^{-y}$,
since $e(p-1)2^{-4p/9}$ decreases for $p\ge14$.

For $1/(p-1)\le y\le\ln 2$, convexity in $y$ gives
\begin{align*}
 e^{-x}+e^{-y}
 &<\exp\left(\tfrac49\bigl((p-1)y-p\ln 2-1\bigr)\right)+e^{-y}\\
 &\le\max\left\{2^{-4p/9}+e^{-1/(p-1)},\
     e^{-4(1+\ln 2)/9}+\tfrac12\right\}<1.
\end{align*}
For $y>\ln 2$,
we direct have $e^{-x}+e^{-y}<1$. We now apply this estimate to~\eqref{eq:partition-m}.
If $\ell y>0$, then dividing both sides
of~\eqref{eq:partition-m} by $e^X$ gives
\begin{align*}
1
&\le e^{-\ell y}
+\ell e^{-x-(\ell-1)y}\min\{1,e(p-1)y\}< e^{-\ell y}
+\ell e^{-(\ell-1)y}(1-e^{-y})\\
&\le e^{-\ell y}
+(1-e^{-y})\sum_{j=0}^{\ell-1}e^{-jy}=1,
\end{align*}
a contradiction.

Hence $\ell y=0$.
In this case, the right-hand side
of~\eqref{eq:partition-m} reduces to $e^X$,
so equality must hold throughout~\eqref{eq:partition-m}.
In particular, the first term must attain its upper
bound in~\eqref{eq:partition-tangent}, that is, $e^{a_1}(1+X-\ell y-a_1)=e^{X-\ell y}$.
By the equality condition in~\eqref{eq:partition-tangent},
we obtain $a_1=X-\ell y=X$.
Recalling that $a_1=bd_W(w_1)$ and $X=bD$, we conclude that $D=d_W(w_1)\le d_G(w_1)\le D$.
Consequently, $\cF$ is a sunflower with core $\{w_1\}$,
which completes the proof.
\end{proof}

\section{The Maximum Capacity of Two and Three Coloring Channels}\label{sec:few}

In this section we consider Problem~\ref{prob:max} for a small number of
channels. Recall that a single coloring channel of size $k$ has
capacity $c(q,k,1)=\log_q k$~\cite[Lemma~1]{BarWacYaa25}.
We next consider two and three channels, all of size $k$.

\subsection{Two Coloring Channels}

We first consider two distinct coloring channels
$F_1,F_2\in\binom{[q]}{k}$, where $q>k\ge2$.
Let $a=|F_1\cap F_2|$. By Theorem~\ref{thm:two IC},
their growth is
\[
 \Lambda_k(a)=\frac{2k-a+\sqrt{a(4k-3a)}}{2}.
\]
Bariffi et al.~\cite[Thm.~VI.9]{BCWY26} showed that
$\Lambda_k(a)$ is strictly increasing on $[0,k/3]$
and strictly decreasing on $[k/3,k]$.
Comparing its values at $\lfloor k/3\rfloor$ and
$\lceil k/3\rceil$ shows that its unique integer
maximizer is $\lfloor(k+1)/3\rfloor$. Since $|F_1\cup F_2|=2k-a\le q$, it follows that $c(q,k,2)=\log_q\Lambda_k(a^*)$ and $a^*=\max\left\{2k-q,
 \left\lfloor\frac{k+1}{3}\right\rfloor\right\}$. For three coloring channels, however, the size of
the union no longer determines the capacity.

\subsection{Three Coloring Channels}

By~\cite{BCWY26}, every optimal
family of three channels of size $k$ over an unrestricted
alphabet is a sunflower. Let $a$ be the largest optimal core
size. Then the unrestricted maximum growth is attainable over
$[q]$ if and only if $q\ge 3k-2a$.
We now determine $c(q,k,3)$ for all $q>k$. For three channels, the size of the union alone no longer
determines the capacity. For example, even if we are told how
many letters occur in just one channel, we still need to know
how these letters are distributed among the three channels.
The following lemma shows that we may distribute these letters
as evenly as possible.

\begin{lemma}\label{lem:three channel}
Let $\cF=\{F_1,F_2,F_3\}\subseteq\binom{[q]}k$, and denote
$u=|F_1\cup F_2\cup F_3|$. For $i\in[3]$, let $p_i$ be the number
of letters appearing in $F_i$ only. For $k+1\le u\le\min(q,3k)$,
let $P=p_1+p_2+p_3$ and
\[
 I_u=\left[\max(0,2u-3k),\left\lfloor\tfrac32(u-k)\right\rfloor\right]\cap\Z.
\]
Up to a permutation of the alphabet, $\cF$ is determined by
$u,p_1,p_2,p_3$. For fixed $u$ and $P$, the maximum capacity is
attained when the $p_i$'s differ by at most one. Furthermore,
$P\in I_u$, and for fixed $u$ the maximum capacity is attained
at either the smallest or the largest element of $I_u$.
\end{lemma}

\begin{proof}
Let $a$ be the size of the common intersection and $d_i$ be
the number belonging to both other sets but not to $F_i$. Let $G$ be the pair graph on the $u$ symbols in $F_1\cup F_2\cup F_3$.
Set $P=p_1+p_2+p_3$ and $h=P+k-u$. Since\begin{align*}
    &u-k = P - p_i +d_i, \text{ for } i\in[3],\\
    &u = a +\sum_{i=1}^3d_i + P,
\end{align*}
we have $d_i=p_i-h, \sum_i d_i=3(u-k)-2P, a=P+3k-2u$.
Thus $P\in I_u$, and $u,p_1,p_2,p_3$ determine $\cF$ up to
a permutation of the alphabet. For $\{i,j,\ell\}=[3]$, $|F_j\setminus F_\ell|=p_j+d_\ell=u-k-p_i$.
Hence, for $P\in I_u$, an integer triple with sum $P$ is feasible
if and only if
\[
 \max\{0,h\}\le p_i<u-k,\qquad i\in[3].
\]
Indeed, the lower bounds ensure that all seven region sizes are
nonnegative, and the upper bounds ensure that the three channels
are distinct.
Let $T_j$ be the number of independent sets of size $j$ in $G$.
Each independent set contains at most one symbol from each set.
Hence $\mu_G(z)=1-uz+T_2z^2-T_3z^3$, where
\begin{align*}
 T_2&=\sum_{i<j}p_ip_j+\sum_i p_id_i
     =(u-k)P - \sum_{i<j}p_ip_j,\\
 T_3&=p_1p_2p_3 .
\end{align*}
By Theorem~\ref{thm:main}, the growth is the largest positive root of
$F_G(\lambda)=\lambda^3-u\lambda^2+T_2\lambda-T_3$.

Suppose $p_i\ge p_j+2$. Replace $(p_i,p_j)$ by
$(p_i-1,p_j+1)$. Both new counts lie between $p_j$ and $p_i$,
so the resulting triple is feasible. Let $G'$ be the pair graph
of the resulting family, let $s=p_i-p_j-1$, and let $\ell$ be
the remaining index. Then $T_2$ decreases by $s$ and $T_3$
increases by $sp_\ell$. Thus, for every $\lambda>0$,
\[
 F_{G'}(\lambda)-F_G(\lambda)=-s(\lambda+p_\ell)<0.
\]
At the largest positive root of $F_G$, the polynomial
$F_{G'}$ is negative and hence has a larger positive root.
Thus every maximizing triple satisfies $|p_i-p_j|\le1$
for all $i,j\in[3]$. 

If $u=k+1$, then $P=0=\min I_u$. Suppose $u\ge k+2$.
For each $P\in I_u$, we may therefore take
\[
 p_i=\left\lfloor\frac{P+i-1}{3}\right\rfloor,
 \qquad i\in[3].
\]
These counts are feasible since $p_1-h=u-k-\left\lceil\frac{2P}{3}\right\rceil\ge0,
~
 p_3=\left\lceil\frac P3\right\rceil
 \le\left\lceil\frac{u-k}{2}\right\rceil<u-k.$
Write $F_{u,P}$ for the resulting polynomial $F_G$.
Increasing $P$ by one amounts to increasing $p_1$ by one
and reordering the three counts. Hence, for $P,P+1\in I_u$, $F_{u,P+1}(\lambda)-F_{u,P}(\lambda)
 =(u-k-p_2-p_3)\lambda-p_2p_3$.
For fixed $\lambda>0$, this difference is nonincreasing in $P$,
since both $p_2$ and $p_3$ are nondecreasing in $P$.
Thus $F_{u,P}(\lambda)$ is concave in the integer variable $P$.
Putting $P_-=\min I_u$ and $P_+=\max I_u$, we obtain
\[
 \min\{F_{u,P_-}(\lambda),F_{u,P_+}(\lambda)\}
 \le F_{u,P}(\lambda).
\]
Taking $\lambda$ to be the largest positive root of $F_{u,P}$
shows that at least one of the two endpoint polynomials
has a positive root at least as large.
\end{proof}

 Which of the two endpoints of $I_u$ should we use for a given alphabet
size? To see how the answer depends on $q$ and $k$, we first allow
the numbers of letters in the various intersections to take
nonnegative real values. We shall then compare the resulting
maximum growth with that obtained for integer values.

An important distinction here is between $q$, the size of the
alphabet, and $u$, the number of letters actually used. A larger
alphabet allows us to use more letters, but it need not be
advantageous to do so. For each arrangement we first maximize
the growth over the possible values of $u\le q$, and then compare
the maxima. A new range begins when full capacity is lost, when
the preferred arrangement changes, or when using more letters
ceases to increase its growth.

Denote $d=q/k$. For $3/2\le d\le3$, let $A(d)=\frac{3+d+\sqrt{3(3-d)(5d-3)}}{6}$. Set $B(3)=1$, and for $1\le d<3$, let $B(d)$ be the unique root $\lambda>(d-1)/2$
of the equation
\[
 \left(\lambda-\frac{d-1}{2}\right)^3
 =\frac{3-d}{2}\lambda^2.
\]

\begin{theorem}\label{thm:three-phases}
For all integers $q>k\ge2$, we have
$0\leq  H(q/k) - q^{c(q,k,3)} < 2$, and
\[
 H(d)=
 \begin{cases}
  dk, & 1<d\le \frac{3}{2},\\
  A(d)k,&\frac{3}{2} \le d\le \frac{21}{10},\\
  \frac{8k}{5},&\frac{21}{10}\le d\le 5-\frac{4\sqrt{13}}{5},\\
  B(d)k,& 5-\frac{4\sqrt{13}}{5} \le d\le 3-\frac{2}{3\sqrt3-2},\\
  \frac{3\sqrt3k}{3\sqrt3-2},& 3-\frac{2}{3\sqrt3-2} \le d.
 \end{cases}
\]
We have $c(q,k,3)=1$ if and only if $q/k\le 3/2$.
In the second and third ranges, the maximum in the real relaxation
is attained by three sets with empty common intersection and
pairwise intersections of equal size. In the fourth and fifth
ranges, it is attained by a sunflower.

Moreover, if $1 < q/k \leq 3/2$ the exact maximum growth is $q$. If $q/k > 3/2$, the exact maximum growth can be
determined by comparing at most seven values. 
\end{theorem}

We first keep the number of letters used by the three channels
fixed. We then allow this number to vary, subject to the size of
the alphabet. We compare the growth in the real relaxation with
that of three coloring channels and finally determine which
integer parameters need to be considered.

\begin{proof}

Fix $k$ and put $d=q/k$. Let $\cF=\{F_1,F_2,F_3\}$ be a family
of three coloring channels of size $k$, and let
$u=|F_1\cup F_2\cup F_3|$. We use the notation of
Lemma~\ref{lem:three channel}.

If $q/k\le3/2$, then $3(q-k)\le q$. Choose three pairwise disjoint
subsets of $[q]$ of size $q-k$ as the complements of the channels.
Every pair of letters meets at most two of these complements and
is therefore contained in some channel. Thus the pairs graph is
$K_q$, giving $q^{c(q,k,3)}=q=kd$
by~\cite[Thm.~4]{BarWacYaa25}.

We now allow the seven region sizes to be nonnegative real
numbers. For fixed $k\le u\le\min\{q,3k\}$, put $r=u/k$
and $P=p_1+p_2+p_3$. As in Lemma~\ref{lem:three channel},
\[
 a=P+3k-2u,\qquad d_i=u-k-P+p_i,\qquad
 \max\{0,2u-3k\}\le P\le\tfrac32(u-k).
\]
The growth in the real relaxation is given by the largest
positive root of
\[
 F(\lambda)=\lambda^3-u\lambda^2+
 \left((u-k)P-\sum_{1\le i<j\le3}p_ip_j\right)\lambda
 -p_1p_2p_3.
\]

For fixed $u$ and $P$, both $\sum_{1\le i<j\le3}p_ip_j$ and
$p_1p_2p_3$ are maximized at $p_1=p_2=p_3=p=P/3$.
This choice is feasible since $d_i=u-k-2P/3\ge0$.
The resulting polynomial is
\[
 G(p;\lambda)=\lambda^3-u\lambda^2+
 3p(u-k-p)\lambda-p^3,
\]
and $\max\left\{0,\frac{2u-3k}{3}\right\}\le p\le\frac{u-k}{2}$.
For every $\lambda>0$, we have $G(P/3;\lambda)\le F(\lambda)$
and
\[
 \frac{\partial^2 G}{\partial p^2}=-6(\lambda+p)<0.
\]
Let $p_-=\max\left\{0,\frac{2u-3k}{3}\right\},$ $p_+=\frac{u-k}{2}$
and let $\lambda_*$ be the largest positive root of $F$.
By the concavity of $G(p;\lambda_*)$ in $p$, we have $ \min\{G(p_-;\lambda_*),G(p_+;\lambda_*)\}
 \le G(P/3;\lambda_*)
 \le F(\lambda_*)=0$
Since $\lim_{\lambda\to\infty}G(p;\lambda)=+\infty$,
the intermediate value theorem gives
\[
 \lambda_*
 \le \max_{p\in\{p_-,p_+\}}
     \max\{\lambda>0:G(p;\lambda)=0\}.
\]
Thus, for fixed $u$, the maximum growth is attained at
one of the two endpoints.

For $1\le r\le3/2$, the lower endpoint is $p=0$, with largest
root $u$. No larger root is possible.

For $3/2\le r\le3$, the lower endpoint is $p=(2u-3k)/3$.
Here $a=0$ and $d_i=(k-p)/2$.We call this arrangement a $3$-cycle,
\[
 F_1=P_1\cup D_2\cup D_3,\quad
 F_2=P_2\cup D_3\cup D_1,\quad
 F_3=P_3\cup D_1\cup D_2,
\]
where the six regions are disjoint, with $|P_i|=p$ and
$|D_i|=(k-p)/2$ for $i\in[3]$. We have $G(p;\lambda)=(\lambda-p)
 \left(\lambda^2-\frac{3k+u}{3}\lambda+p^2\right)$.
The larger root of the quadratic factor is at least $p$, and hence
\[
 \lambda=\frac{u+3k+\sqrt{3(3k-u)(5u-3k)}}6=kA(r).
\]
By the arithmetic-geometric mean inequality, $\sqrt{5(3k-u)\cdot3(u-3k/5)}
 \le\frac{5(3k-u)+3(u-3k/5)}2=\frac{33k}{5}-u$.
Thus $\lambda\le8k/5$, with equality precisely when
$5(3k-u)=3(u-3k/5)$, i.e., $u=21k/10$. Moreover,
\[
 A''(r)=\frac{-54}{[3(3-r)(5r-3)]^{3/2}}<0,
 \qquad 3/2<r<3.
\]
Hence $A$ increases up to $21/10$ and decreases thereafter.
Subject to $u\le q$, this branch attains its maximum at
$u=\min\{q,21k/10\}$ whenever $d\ge3/2$.

At the upper endpoint $p=(u-k)/2$, the three channels form
a sunflower $\sun(k-p,p,p,p)$ with core size $k-p=(3k-u)/2$.
We have $G(p;\lambda)=(\lambda-p)^3-(k-p)\lambda^2$.
For $u<3k$, the function $(\lambda-p)^3/\lambda^2$ is strictly
increasing for $\lambda>p$, so the largest root is
$\lambda=kB(r)$. At $u=3k$ it is $k$. As before,
\[
 \frac{\lambda}{k}
 =\frac{r-1}{2}
 +\sqrt[3]{\frac{3-r}{2}\left(\frac{\lambda}{k}\right)^2}
 \le 1+\frac{2}{3\sqrt3}\frac{\lambda}{k}.
\]
Indeed, apply the arithmetic-geometric mean inequality to
$(3-r)/2$ and two copies of $\lambda/(3\sqrt3 k)$.
It follows that $\lambda\le \frac{3\sqrt{3}}{3\sqrt{3}-2}k$, with equality precisely
when $(3-r)/2=\lambda/(3\sqrt3 k)$, i.e., $r=3-\frac{2}{3\sqrt{3}-2}$.

To see how the growth varies with $u$, differentiate
$(\lambda-p)^3=(k-p)\lambda^2$, where $p=(u-k)/2$. For $k<u<3k$,
\[
 3(\lambda-p)^2\left(\frac{d\lambda}{du}-\frac12\right)
 =-\frac12\lambda^2+2(k-p)\lambda\frac{d\lambda}{du}.
\]
Using the root equation, we obtain
\begin{equation}\label{eq:three-sun-derivative}
 \frac{d\lambda}{du}
 =\frac{3(\lambda-p)^2-\lambda^2}
 {2(\lambda-p)^2(1+2p/\lambda)}<1.
\end{equation}
Here the denominator is positive and the numerator is at most
$2(\lambda-p)^2$. By the root equation and the bound $B(r)\le \frac{3\sqrt{3}}{3\sqrt{3}-2}$,
$B(r)\to1$ as $r\to3^-$. Since $B(1)=B(3)=1<C_1$ and the
derivative has no other zero, $B$ increases up to $3-\frac{2}{3\sqrt{3}-2}$
and decreases thereafter. Subject to $u\le q$, the maximizing
union size is $\min\{q,\parenv*{3-\frac{2}{3\sqrt{3}-2}}k\}$.

It remains to compare the two maxima. For $3/2\le r\le21/10$,
put $\alpha=(2r-3)/3$ and $\beta=(r-1)/2$. Substituting
$\lambda=kA(r)$ and using $G(k\alpha;\lambda)=0$, we obtain
\[
 \frac{G(k\beta;kA(r))}{k^3}
 =(\beta-\alpha)
 \bigl(3(\beta-\alpha)A(r)-\alpha^2-\alpha\beta-\beta^2\bigr).
\]
On this interval, $3(\beta-\alpha)A(r)=(3-r)A(r)/2$ is concave,
since $A'\ge0$ and $A''<0$. Its minimum is therefore attained
at an endpoint. Thus $3(\beta-\alpha)A(r)\ge\min\{9/8,18/25\}=18/25
 >273/400\ge\alpha^2+\alpha\beta+\beta^2$,
where the last inequality uses $0\le\alpha\le2/5$ and
$0\le\beta\le11/20$. Hence $G(k\beta;kA(r))>0$.
Then $A(r)>B(r)$.

For $d\ge21/10$, the maximum growth of the $3$-cycle is $8k/5$.
To find where the increasing sunflower branch attains this value,
we set $B(d)=8/5$. The equation $\left(\frac85-\frac{d-1}{2}\right)^3
 =\frac{3-d}{2}\left(\frac85\right)^2$
reduces to $(5d-13)(25d^2-250d+417)=0$.
Its only root in $[21/10,3-\frac{2}{3\sqrt{3}-2}]$ is $5-4\sqrt{13}/5$.

For $d\ge 3-\frac{2}{3\sqrt{3}-2}$, the sunflower retains its maximum $\frac{3\sqrt{3}}{3\sqrt{3}-2}k>8k/5$
by using $\parenv*{3-\frac{2}{3\sqrt{3}-2}}k$ letters in the real relaxation.
This proves the five ranges in Table~\ref{tab:three-channel-growth}
and Fig.~\ref{fig:phase}.

\begin{figure*}[!t]\label{fig:curves}
    \centering
    \includegraphics[width=0.95\textwidth]{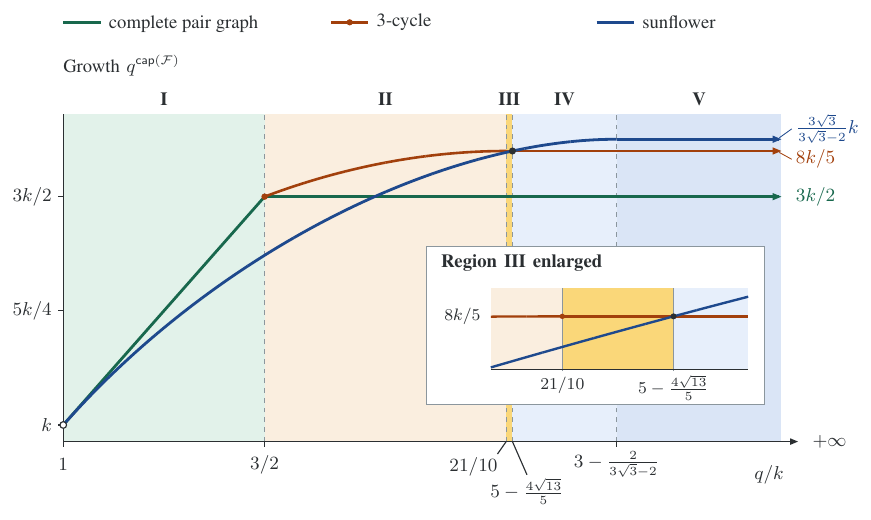}
    \caption{Growth of the complete pair graph, the $3$-cycle, and the
    sunflower as a function of $d=q/k$ in the real relaxation.}
    \label{fig:phase}
\end{figure*}

\begin{table}[t]~\label{tab:3channels}
\centering
\caption{Maximum normalized growth for three channels with real sizes.
Here $d=q/k$.}
\label{tab:three-channel-growth}
\begin{tabular}{lc}
\hline
Range of $d$ & Maximum $\lambda/k$  \\
\hline
$1<d\le \frac32$                & $d$                         \\
$\frac32<d\le \frac{21}{10}$    & $A(d)$                     \\
$\frac{21}{10}<d\le 5-\frac{4\sqrt{13}}{5}$        & $\frac85$        \\
$5-\frac{4\sqrt{13}}{5} < d \le 3 - \frac{2}{3\sqrt{3}-2}$                  & $B(d)$                     \\
$3 - \frac{2}{3\sqrt{3}-2}<d$                         & $\frac{3\sqrt{3}}{3\sqrt{3}-2}$                      \\
\hline
\end{tabular}
\end{table}

By Lemma~\ref{lem:three channel}, it suffices to consider
the two endpoints of $I_u$. For $P=\min I_u$, the real upper bound is unimodal in $u$,
maximized at $u_0=\min\{q,21k/10\}$, and attained whenever
$3\mid u$. Thus it suffices to consider $3m\le u\le3m+3$, where $m=\lfloor u_0/3\rfloor$. For $P=\max I_u$, put $p=(u-k)/2$.
Since $T_2=\lceil3p^2\rceil$ and $T_3\le p^3$,
the growth is at most $kB(u/k)$, with equality
whenever $2\mid(u-k)$. Since this bound is unimodal in
$u$ and maximized at $u_1=\min\{q,\left(3-\frac{2}{3\sqrt3-2}\right)k\}$, it suffices
to consider
\[
 k+2n\le u\le k+2n+2,\qquad
 n=\left\lfloor\frac{u_1-k}{2}\right\rfloor.
\]
Consequently, at most $4+3=7$ feasible pairs $(u,P)$
need to be compared.
\end{proof}

\section{Conclusion}\label{sec:conclusion}

In this paper we studied how to choose a sequence of coloring
channels of prescribed sizes so as to maximize its capacity.
For a given sequence of channels, we expressed the capacity in
terms of the smallest positive root of the signed independence
polynomial of the pairs graph. In particular, we found the
capacity of a cycle, a question left open in~\cite{YuSch26}.

For channels of size two, we determined the maximum capacity
and described all optimal families. We used this result to
bound the capacity for larger channel sizes and gave conditions
under which incomplete block designs attain the bound.
We then showed that, for sufficiently many channels of bounded
sizes, a sunflower with a core of size one is the unique optimal
family up to a permutation of the alphabet, whenever the
alphabet is large enough to contain it. Finally, we studied
how to choose three channels of equal size.

The following question remains open. Fix $k\ge3$ and let $t$ be
large. If $q<1+(k-1)t$, we cannot form a sunflower with a core of
size one. When the construction of Theorem~\ref{thm:uniform} is
also unavailable, how should we choose the $t$ channels? In
particular, it would be interesting to determine the exact
capacity and the optimal families when $\sqrt t=o(q)$ and $q=o(t)$.

\appendices
\section{A Deletion Proof of the Quasi-Clique Theorem}\label{app:quasi-clique}

We prove Theorem~\ref{thm:extremal graph} and the equality
cases of Gubarev~\cite[Thm.~8.1 and Cor.~9.1]{Gub18}. Write $r_G$ for the smallest positive root of $\mu_G$.
The formula $q^{\ccap(G)}=1/r_G$ of Theorem~\ref{thm:main}
also holds when $G$ has isolated vertices. Indeed, if $G'$
is obtained by deleting all isolated vertices and has at least
one edge, then the capacity does not change. For $0\le m\le\binom q2$, write $m=\binom a2+e, ~1\le a\le q, ~0\le e<a,$ and $P_{q,m}(z)=(1-z)^a-z(1-z)^e-(q-a-1)z$.
Then it is clear that $P_{q,m}=\mu_{\overline{qc(a,e)}}$, where
we set $qc(q,0)=K_q$.

\begin{proof}[Proof of Theorem~\ref{thm:extremal graph}]
Let $s=\min\{z>0:\mu_{G[U]}(z)=0,\ 
        \emptyset\ne U\subseteq V(G)\}$.
For every induced subgraph $J$ of $G$, every $v\in V(J)$,
and $0\le z\le s$, the deletion identity gives $0\le\mu_J(z)
 =\mu_{J-v}(z)-z\mu_{J-N_J[v]}(z)
 \le\mu_{J-v}(z)$.
Thus $0\le\mu_G(s)\le\min_{U\subseteq V(G)}\mu_{G[U]}(s)=0$,
and hence $s=r_G$.

Fix $0<z<1$ with $z\le r_G$, and let $y=1-z$.
Since $\mu_{J-N_J[v]}(z)\ge\mu_{J-v}(z)$,
we have $\mu_J(z) = \mu_{J-v}(z)- z\mu_{J-N_J[v]}(z)\le y\mu_{J-v}(z)\le y^{|V(J)|}$,
with equality if and only if $J$ is empty graph.
Indeed, if $uv\in E(J)$, then $\mu_J(z)\le y^{|V(J)|-2}\mu_{K_2}(z)=y^{|V(J)|-2}(1-2z)<y^{|V(J)|}$.

Let $H=\overline G$ and $m=|E(H)|=\binom a2+e$,
where $0\le e<a$. We prove by induction on $q$ that
\begin{equation}\label{eq:qc-bound}
 \mu_G(z)\ge P_{q,m}(z).
\end{equation}
If $H=K_q$, both sides equal $y^q$.
Otherwise, choose one minimum degree vertex $v\in V(H)$ with $d_H(v)=d$.
Since $q\ge a+1$, we have $qd\le2m<a(a+1)$ then $d\le a-1$.
By induction and $r_{G-v}\ge r_G$,
\begin{equation}\label{eq:qc-step}
\begin{aligned}
 \mu_G(z)=\mu_{G-v}(z)-z\mu_{G[N_H(v)]}(z)\ge P_{q-1,m-d}(z)-zy^d.
\end{aligned}
\end{equation}
Since
\[
 m-d=
 \begin{cases}
 \binom a2+e-d,&d\le e,\\
 \binom{a-1}2+a-1+e-d,&d>e,
 \end{cases}
\]
By direct substitution, we obtain
\begin{equation}\label{eq:qc-difference}
\begin{aligned}
 &P_{q-1,m-d}(z)-zy^d-P_{q,m}(z)\\
 &\qquad=
 \begin{cases}
 z(1-y^d)(1-y^{e-d}),&d\le e,\\
 z(y^e-y^d)(1-y^{a-1-d}),&d>e
 \end{cases}\\
 &\qquad\ge0.
\end{aligned}
\end{equation}
This proves~\eqref{eq:qc-bound}. For $G$ nonempty, we have $P_{q,m}(r_G)\le\mu_G(r_G)=0$,
and the smallest positive root $\rho_{q,m}$ of $P_{q,m}$
satisfies $\rho_{q,m}\le r_G$. 

Suppose equality holds. By~\eqref{eq:qc-step},
equality holds for $G-v$ and $H[N_H(v)]\cong K_d$.
The case $d=0$ follows immediately by induction.
If $d>e$, then~\eqref{eq:qc-difference} gives $d=a-1$.
Thus $H[N_H[v]]\cong K_a$, and for any
$w\in V(H)\setminus N_H[v]$,
\[
 \binom a2+e=m\ge |E(H[N_H[v]])|+d_H(w)\geq 
\binom a2+d_H(w)
 \ge\binom a2+d,
\]
a contradiction. Hence $0<d\le e$, and
\eqref{eq:qc-difference} implies $d=e$.
By induction, $ H-v\cong K_a\sqcup(q-a-1)K_1$.
Since $H[N_H(v)]\cong K_e$, either $N_H(v)\subseteq V(K_a)$,
or $e=1$ and the unique neighbor of $v$ is isolated in $H-v$.
Conversely, both constructions have the same clique counts
as the quasi-clique and hence attain equality.
\end{proof}

\bibliographystyle{ieeetr}
\bibliography{allbib}

@inproceedings{BarWacYaa25,
  author    = {Jessica Bariffi and Antonia Wachter-Zeh and Eitan Yaakobi},
  title     = {Sequence reconstruction over coloring channels for protein identification},
  booktitle = {Proc. 2025 IEEE Int. Symp. Information Theory (ISIT)},
  address   = {Ann Arbor, MI, USA},
  year      = {2025},
  month     = jun,
  pages     = {1--6},
  doi       = {10.1109/ISIT63088.2025.11195624}
}

@misc{YuSch26,
  author        = {Wenjun Yu and Moshe Schwartz},
  title         = {On the capacity of sequences of coloring channels},
  year          = {2026},
  month         = apr,
  howpublished  = {arXiv:2604.08234 [cs.IT]},
  eprint        = {2604.08234},
  archivePrefix = {arXiv},
  primaryClass  = {cs.IT},
  doi           = {10.48550/arXiv.2604.08234},
  url           = {https://arxiv.org/abs/2604.08234}
}

@incollection{Maz95,
  author    = {Antoni Mazurkiewicz},
  title     = {Introduction to trace theory},
  editor    = {Volker Diekert and Grzegorz Rozenberg},
  booktitle = {The Book of Traces},
  publisher = {World Scientific},
  address   = {Singapore},
  year      = {1995},
  pages     = {3--41},
  doi       = {10.1142/9789814261456_0001}
}

@article{CorPer85,
  author  = {Robert Cori and Dominique Perrin},
  title   = {Automates et commutations partielles},
  journal = {RAIRO. Informatique th{\'e}orique},
  volume  = {19},
  number  = {1},
  pages   = {21--32},
  year    = {1985},
  doi     = {10.1051/ita/1985190100211}
}

@book{CF69,
  author    = {Pierre Cartier and Dominique Foata},
  title     = {Probl{\`e}mes combinatoires de commutation et r{\'e}arrangements},
  series    = {Lecture Notes in Mathematics},
  volume    = {85},
  publisher = {Springer-Verlag},
  address   = {Berlin, Germany},
  year      = {1969},
  doi       = {10.1007/BFb0079468}
}

@inproceedings{Abbes,
  author    = {Samy Abbes and Jean Mairesse},
  title     = {Uniform generation in trace monoids},
  booktitle = {Mathematical Foundations of Computer Science 2015},
  series    = {Lecture Notes in Computer Science},
  volume    = {9234},
  publisher = {Springer},
  year      = {2015},
  pages     = {63--75},
  doi       = {10.1007/978-3-662-48057-1_5}
}

@book{FlaSed09,
  author    = {Philippe Flajolet and Robert Sedgewick},
  title     = {Analytic Combinatorics},
  publisher = {Cambridge University Press},
  address   = {Cambridge, U.K.},
  year      = {2009},
  doi       = {10.1017/CBO9780511801655}
}

@article{GolSan00,
  author  = {Massimiliano Goldwurm and Massimo Santini},
  title   = {Clique polynomials have a unique root of smallest modulus},
  journal = {Information Processing Letters},
  volume  = {75},
  number  = {3},
  pages   = {127--132},
  year    = {2000},
  doi     = {10.1016/S0020-0190(00)00086-7}
}

@article{AbbMai15,
  author  = {Samy Abbes and Jean Mairesse},
  title   = {Uniform and {Bernoulli} measures on the boundary of trace monoids},
  journal = {Journal of Combinatorial Theory, Series A},
  volume  = {135},
  pages   = {201--236},
  year    = {2015},
  doi     = {10.1016/j.jcta.2015.05.003}
}

@article{GutHar83,
  author  = {Ivan Gutman and Frank Harary},
  title   = {Generalizations of the matching polynomial},
  journal = {Utilitas Mathematica},
  volume  = {24},
  pages   = {97--106},
  year    = {1983}
}

@article{Csi13,
  author  = {P{\'e}ter Csikv{\'a}ri},
  title   = {Note on the smallest root of the independence polynomial},
  journal = {Combinatorics, Probability and Computing},
  volume  = {22},
  number  = {1},
  pages   = {1--8},
  year    = {2013},
  doi     = {10.1017/S0963548312000302}
}

@article{ScottSokal05,
  author  = {Alexander D. Scott and Alan D. Sokal},
  title   = {The repulsive lattice gas, the independent-set polynomial, and the {Lov{\'a}sz} local lemma},
  journal = {Journal of Statistical Physics},
  volume  = {118},
  number  = {5--6},
  pages   = {1151--1261},
  year    = {2005},
  doi     = {10.1007/s10955-004-2055-4}
}

@misc{Gub18,
  author = {Vsevolod Gubarev},
  title = {{PC}-polynomial of graph},
  howpublished = {arXiv:1808.03932 [math.CO]},
  year = {2018},
  eprint = {1808.03932},
  archivePrefix = {arXiv},
  primaryClass = {math.CO},
  doi = {10.48550/arXiv.1808.03932},
  url = {https://arxiv.org/abs/1808.03932}
}

@incollection{GorSti07,
  author    = {Daniel M. Gordon and Douglas R. Stinson},
  title     = {Coverings},
  booktitle = {Handbook of Combinatorial Designs},
  editor    = {Charles J. Colbourn and Jeffrey H. Dinitz},
  edition   = {2nd},
  publisher = {Chapman \& Hall/CRC},
  address   = {Boca Raton, FL, USA},
  year      = {2007},
  pages     = {365--373},
  url       = {https://dmgordon.org/papers/hcd.pdf}
}

@article{DukLamLin16,
  author = {Peter Dukes and Esther R. Lamken and Alan C. H. Ling},
  title = {An existence theory for incomplete designs},
  journal = {Canadian Mathematical Bulletin},
  volume = {59},
  number = {2},
  pages = {287--302},
  year = {2016},
  doi = {10.4153/CMB-2015-073-7}
}

@article{DukLam19,
  author = {Peter J. Dukes and Esther R. Lamken},
  title = {Constructions and uses of incomplete pairwise balanced designs},
  journal = {Designs, Codes and Cryptography},
  volume = {87},
  number = {12},
  pages = {2729--2751},
  year = {2019},
  doi = {10.1007/s10623-019-00645-6}
}

@article{OhaEtAl19,
  author  = {Shilo Ohayon and Arik Girsault and Maisa Nasser and Shai Shen-Orr and Amit Meller},
  title   = {Simulation of single-protein nanopore sensing shows feasibility for whole-proteome identification},
  journal = {PLoS Computational Biology},
  volume  = {15},
  number  = {5},
  pages   = {e1007067},
  month   = may,
  year    = {2019},
  doi     = {10.1371/journal.pcbi.1007067}
}

@article{Lev01,
  author  = {Vladimir I. Levenshtein},
  title   = {Efficient reconstruction of sequences},
  journal = {IEEE Trans. Inf. Theory},
  volume  = {47},
  number  = {1},
  pages   = {2--22},
  month   = jan,
  year    = {2001},
  doi     = {10.1109/18.904499}
}

@article{LevSub01,
  author  = {Vladimir I. Levenshtein},
  title   = {Efficient reconstruction of sequences from their subsequences or supersequences},
  journal = {Journal of Combinatorial Theory, Series A},
  volume  = {93},
  number  = {2},
  pages   = {310--332},
  month   = feb,
  year    = {2001},
  doi     = {10.1006/jcta.2000.3081}
}

@article{HorYaa19,
  author  = {Michal Horovitz and Eitan Yaakobi},
  title   = {Reconstruction of sequences over non-identical channels},
  journal = {IEEE Trans. Inf. Theory},
  volume  = {65},
  number  = {2},
  pages   = {1267--1286},
  month   = feb,
  year    = {2019},
  doi     = {10.1109/TIT.2018.2859813}
}

@article{ReeSti89,
  author  = {Rolf Rees and Douglas R. Stinson},
  title   = {On the existence of incomplete designs of block size four having one hole},
  journal = {Utilitas Mathematica},
  volume  = {35},
  pages   = {119--152},
  year    = {1989}
}

@article{CarYus98,
  author  = {Yair Caro and Raphael Yuster},
  title   = {Covering graphs: The covering problem solved},
  journal = {Journal of Combinatorial Theory, Series A},
  volume  = {83},
  number  = {2},
  pages   = {273--282},
  month   = aug,
  year    = {1998},
  doi     = {10.1006/jcta.1998.2867}
}

@article{BCWY26,
  author  = {Jessica Bariffi and Tomer Cohen and
             Antonia Wachter-Zeh and Eitan Yaakobi},
  title   = {Capacity and Reconstructibility of Coloring Channels},
  journal = {arXiv preprint arXiv:2612.27023},
  year    = {2026},
  month   = dec
}

\end{document}